\documentclass[letterpaper]{article} %
\usepackage{aaai2027}  %
\usepackage{multirow}

\usepackage[hyphens]{url}  %
\usepackage{graphicx} %
\usepackage{natbib}  %
\usepackage{caption} %
\usepackage{amsmath}
\usepackage{amssymb}
\usepackage{amsfonts}
\usepackage{booktabs}   %
\title{SpreadRAG: Evidence Spread as a Difficulty Axis for Multi-Evidence Retrieval}
\author{
    Sahngmin Yoo\textsuperscript{\rm 1}\thanks{Work done prior to joining Amazon.},
    Sehyun Kwon\textsuperscript{\rm 2}\corresponding
}
\affiliations{
    \textsuperscript{\rm 1}Amazon Web Services\\
    \textsuperscript{\rm 2}Hanyang University ERICA\\
    sahngmin@amazon.com, sehyunk@hanyang.ac.kr
}

\begin{document}

\maketitle

\begin{abstract}
Multi-hop retrieval-augmented generation requires retrieving complementary
passages within a limited top-$K$ budget. A single-vector dense retriever ranks all passages from one query direction, even when the required evidence lies far apart in embedding space. We quantify this dispersion using \emph{evidence spread}, the minimum angular radius of a spherical cap enclosing the gold-passage embeddings for a given encoder. Across existing multi-hop benchmarks and dense
retrievers, Recall@$K$ generally declines as spread increases. However,
existing benchmarks sparsely cover high-spread cases and unevenly represent
spread levels. We therefore introduce \texttt{SpreadRAG}, a Wikipedia-based
stress test with 31,089 audited queries and broad spread variation within each
evidence count. Experiments across retrievers, corpus scales, and retrieval
interventions show that performance degrades systematically along this axis,
with dense single-vector retrievers particularly affected at high spread.
These findings suggest that evidence spread captures a previously underexamined
difficulty axis for dense multi-hop retrieval.
\end{abstract}
\begin{links}
  \link{Dataset}{https://huggingface.co/datasets/Sahngmin/SpreadRAG}
\end{links}

\section{Introduction}

Retrieval-augmented generation (RAG) enables language models to answer
knowledge-intensive queries using evidence retrieved from an external corpus
\cite{lewis2020rag}. A common first-stage retriever is a dense dual encoder,
which maps a query and each passage to a single vector and ranks passages by
inner product \cite{karpukhin2020dpr}. This interface is scalable and compatible
with approximate nearest-neighbor search. However, many compositional queries
require multiple complementary passages rather than one individually relevant
document. Retrieval must therefore cover the required passages within a limited
top-$K$ budget, since missing a passage can leave the generator with incomplete
evidence. Unlike single-document retrieval, success depends on covering several
distinct facts simultaneously and may be determined by the least accessible
gold passage rather than average query--passage relevance. We refer to this
set-coverage problem within multi-hop RAG as \emph{multi-evidence retrieval}.
This motivates analyzing the geometry of the gold evidence set as a whole.

This set-coverage requirement creates a geometric challenge for single-vector
retrieval. A single query vector induces one ranking over the corpus, although
the passages required by the query may represent distinct semantic facets and
lie far apart in embedding space. For example, answering the query
\textit{``Which city hosted the 2012 Summer Olympics and is home to both
the British Museum and the BBC?''}
may require evidence about a sporting event, a museum, and a media organization.
These passages are jointly relevant to the same query but need not form a
compact neighborhood.

\begin{figure}[t]
  \centering
  \includegraphics[width=\columnwidth]{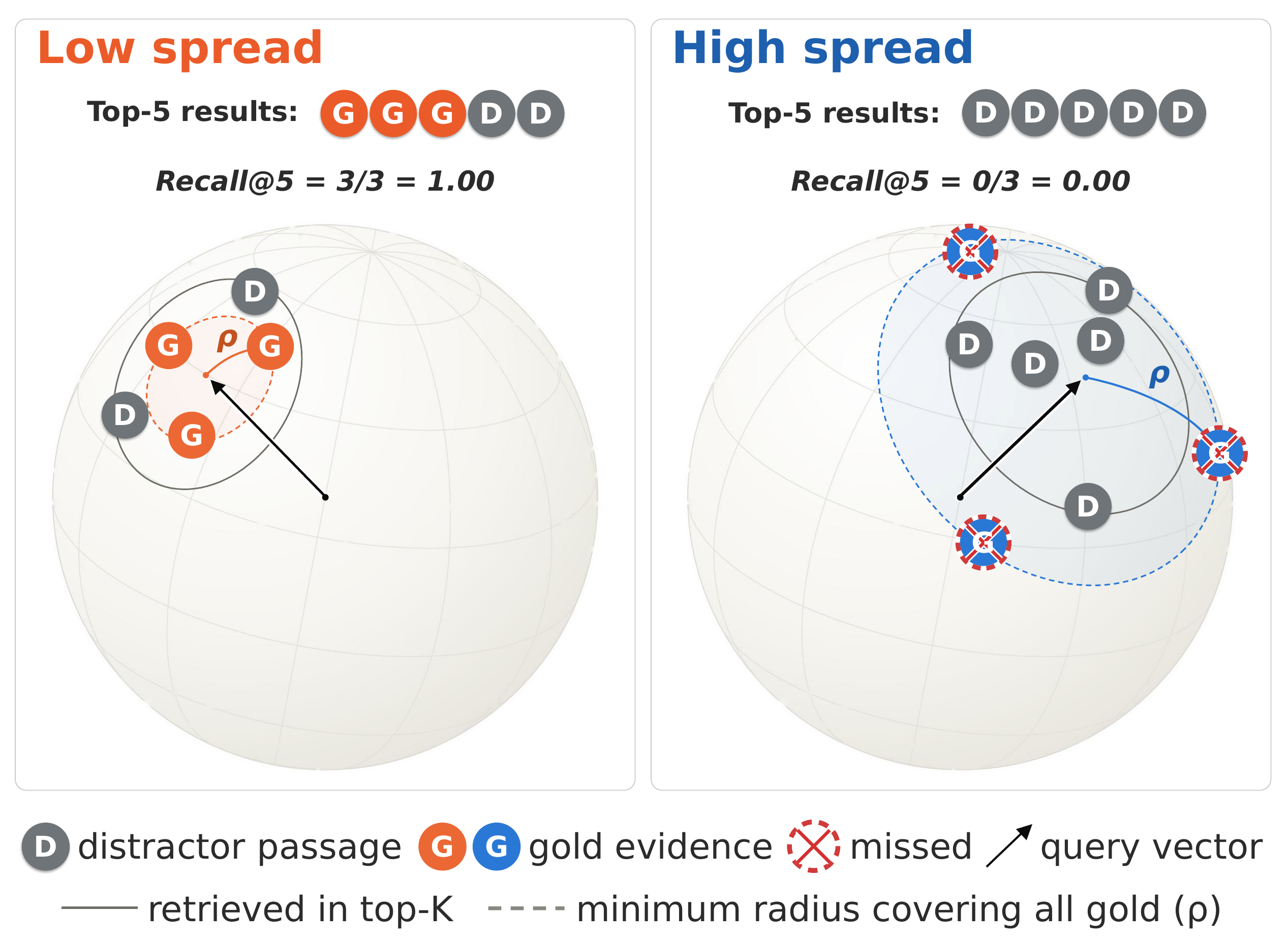}
  \caption{\textbf{Evidence spread and top-5 retrieval from a single query vector.}
  The dashed boundary shows the minimum radius covering all gold passages,
  while the solid boundary encloses the top-5 results. With low spread (left),
  the gold passages are compact and fully retrieved. With high spread (right),
  the required coverage is wider, allowing distractors to occupy the top-5
  before all gold passages are reached.}
  \label{fig:teaser}
\end{figure}

We characterize this challenge through the geometry of the gold-passage set.
We define \emph{evidence spread} as the minimum angular radius of a spherical
cap containing all gold-passage embeddings for a given encoder. Although spread
is model-dependent, within an embedding space it has a clear operational
meaning: it is the smallest coverage radius achievable by any single vector.
As illustrated in Fig.~\ref{fig:teaser}, compact gold passages can be covered
by one local neighborhood, whereas dispersed passages require a wider coverage
region. Large spread is not sufficient for retrieval failure, since the region
may contain few competing passages. As the distractor pool grows, however, more can outrank the least similar gold passage and consume the fixed top-$K$ budget.

This view also separates model-side improvements from changes to the retrieval
interface. Fine-tuning may move the query vector or reshape the embedding
space, while reranking can reorder candidates retrieved by the first stage.
Both nevertheless retain the requirement that one initial vector cover all
query facets. Multi-query methods instead distribute the coverage burden across
several targeted searches. We investigate whether retrieval performance
declines with evidence spread, whether distractor growth amplifies this decline,
and which interventions are most effective for high-spread queries.

Existing multi-hop benchmarks provide natural questions and annotated evidence,
and we observe a consistent negative relationship between spread and
Recall@$K$ within these datasets, including at fixed evidence count. However,
they were not designed to examine this geometric factor in isolation:
high-spread examples are sparse, spread levels are unevenly represented, and
evidence count varies alongside spread. They provide observational
evidence of the phenomenon but limited resolution in the high-spread regime.

To support controlled evaluation, we introduce \texttt{SpreadRAG}, a
Wikipedia-based stress test containing 31{,}089 audited queries over a
369{,}281-passage corpus. Each query requires
$m\!\in\!\{2,\ldots,7\}$ passages from distinct articles, and the benchmark
provides wide spread variation within every evidence count. Evidence sets are
selected using embedding geometry rather than retrieval outcomes, and a
two-sided label audit removes queries with plausible unlabeled positives or
invalid gold passages. This construction enables matched-$m$ comparisons
across spread levels. We test whether the pattern persists with encoders unused in benchmark construction. Our contributions are threefold:
\begin{itemize}
\item We introduce \emph{evidence spread} as a geometric diagnostic of the minimum angular radius needed to cover a query’s gold passages in a given embedding space.
We connect spread to distractor competition under top-$K$ retrieval and show
that Recall@$K$ declines with spread across existing multi-hop benchmarks,
even at fixed evidence count.

\item We introduce \texttt{SpreadRAG}, a controlled stress test with dense
coverage of the high-spread regime and wide spread variation within each
evidence count.

\item We show that dense single-vector retrievers are more sensitive to spread
than sparse retrievers and become vulnerable as the distractor population
grows. Fine-tuning provides modest gains and reranking has limited or mixed
effects, whereas query decomposition substantially improves high-spread
robustness. We show that missing source passages account for most omitted
answer claims.
\end{itemize}
\section{Related Work}

\paragraph{Single-vector retrieval and representation bottlenecks.}
Dense retrievers map each query and passage to a fixed-dimensional vector,
supporting efficient retrieval across large corpora, tasks, and domains
\cite{izacard2021contriever,wang2022e5,thakur2021beir,muennighoff2023mteb}.
This efficiency comes with a restrictive interface: one query vector must
induce a ranking that places every required passage above competing
distractors. Recent theoretical work studies which relevance patterns and
top-$K$ document sets embedding-based retrieval can realize at a given
dimension \cite{weller2026theoretical}. Late-interaction models such as ColBERT
reduce this compression by retaining token-level representations, while recent
work accelerates multi-vector search by reducing it to single-vector search
\cite{khattab2020colbert,jaasaari2026lemur}. Rather than characterizing
worst-case capacity or proposing a richer architecture, we study the
instance-level geometry of a query's gold-passage set and how it relates to
retrieval performance.

\paragraph{Retrieval interfaces for multi-hop reasoning.}
Multi-hop retrieval systems gather complementary evidence through iterative
retrieval, generated document identifiers, and query decomposition
\cite{xiong2021mdr,khattab2021baleen,lee2022generative,zhang2024beam,
min2019decomp,press2023selfask,trivedi2023ircot}. These methods replace a
single global search with multiple targeted or evidence-conditioned searches,
allowing different representations to capture different facets of the
information need. This added flexibility typically requires more retrieval,
generation, or reasoning steps, and its benefit may depend on how dispersed
the required evidence is. Prior work primarily evaluates improvements in
aggregate multi-hop performance. We instead use \emph{evidence spread} to
identify when the single-vector interface is most vulnerable and when
multi-query retrieval provides the largest gains.

\paragraph{Benchmarks for multi-evidence retrieval.}
Multi-hop QA and verification benchmarks annotate evidence distributed across
multiple documents, facts, or reasoning steps. Representative datasets include
HotpotQA \cite{yang2018hotpotqa}, WikiHop \cite{welbl2018wikihop},
2WikiMultiHopQA \cite{ho2020twowiki}, MuSiQue
\cite{trivedi2022musique}, and HoVer \cite{jiang2020hover}. QASC
\cite{khot2020qasc} and StrategyQA \cite{geva2021strategyqa} likewise require
combining multiple facts, while FRAMES \cite{krishna2025frames}, GRADE
\cite{lee2025grade}, MultiHop-RAG \cite{tang2024multihoprag}, and FanOutQA
\cite{zhu2024fanoutqa} extend multi-document evaluation to RAG and
language-model settings. These benchmarks provide broad, naturalistic
evaluation, but they were not constructed to control the geometry of the gold
evidence. Their high-spread regions are therefore sparsely and unevenly
populated, and spread coverage varies with evidence-set size.
\texttt{SpreadRAG} complements them with a controlled stress test that provides
wide spread variation within each evidence count and dense coverage of the
high-spread regime, enabling comparisons at matched evidence counts.
\section{Problem Formulation}
\label{sec:formulation}

\paragraph{Single-vector multi-evidence retrieval.}
Let $\mathcal{D}=\{d_1,\ldots,d_n\}$ be a passage corpus and
$\mathcal{E}_q\subseteq\mathcal{D}$ the set of gold passages for query $q$,
with $m=|\mathcal{E}_q|$. A dense dual encoder
\cite{karpukhin2020dpr} maps $q$ and each passage $d_j$ to unit-normalized
embeddings $\mathbf{u}_q,\mathbf{v}_j\in\mathbb{R}^p$. Passages are ranked by
\[
s(q,d_j)=\mathbf{u}_q^\top\mathbf{v}_j,
\]
equivalently by increasing angular distance. Let $\mathcal{R}_K(q)$ be the
set of the $K$ highest-scoring passages. We measure retrieval performance by
\begin{equation}
\operatorname{Recall@}K(q)
=
\frac{|\mathcal{R}_K(q)\cap\mathcal{E}_q|}{|\mathcal{E}_q|}.
\label{eq:recall}
\end{equation}

\paragraph{Evidence spread.}
Let $\mathbf{v}_1,\ldots,\mathbf{v}_m$ be the normalized embeddings of the
gold passages, and let $[m]=\{1,\ldots,m\}$. We define \emph{evidence spread}
as the minimum angular radius of a spherical cap containing the complete gold
set:
\begin{equation}
\begin{aligned}
\rho(\mathcal{E}_q)
&=
\min_{\|\mathbf{u}\|_2=1}
\max_{i\in[m]}
\arccos\left(\mathbf{u}^{\top}\mathbf{v}_i\right)
\\
&=
\arccos\left(
\max_{\|\mathbf{u}\|_2=1}
\min_{i\in[m]}
\mathbf{u}^{\top}\mathbf{v}_i
\right).
\end{aligned}
\label{eq:spread}
\end{equation}
A minimizer $\mathbf{u}^{\star}$ is the center direction of a minimum
enclosing spherical cap \cite{welzl1991smallest,badoiu2003coresets}. It
minimizes the largest angular deviation from the gold passages and is
determined solely by their geometry. Consequently, $\rho(\mathcal{E}_q)$
characterizes the smallest radius with which a single vector can cover the
complete gold set.

\paragraph{Computing evidence spread.}
Let
$\mathbf{V}=[\mathbf{v}_1,\ldots,\mathbf{v}_m]\in\mathbb{R}^{p\times m}$ and
$\Delta_m=\{\boldsymbol{\alpha}\in\mathbb{R}_{+}^{m}:
\mathbf{1}^{\top}\boldsymbol{\alpha}=1\}$. We compute the minimum-norm point
in the convex hull of the gold embeddings \cite{wolfe1976nearest}:
\begin{equation}
\boldsymbol{\alpha}^{\star}
\in
\arg\min_{\boldsymbol{\alpha}\in\Delta_m}
\|\mathbf{V}\boldsymbol{\alpha}\|_2^2,
\qquad
\mathbf{c}^{\star}
=
\mathbf{V}\boldsymbol{\alpha}^{\star}.
\label{eq:min_norm}
\end{equation}
When $\rho(\mathcal{E}_q)<\pi/2$, a minimum-radius center is
$\mathbf{u}^{\star}=\mathbf{c}^{\star}/\|\mathbf{c}^{\star}\|_2$. If
$\|\mathbf{c}^{\star}\|_2\approx0$, we instead optimize
Eq.~\eqref{eq:spread} directly on the unit sphere. We report
\begin{equation}
\widehat{\rho}(\mathcal{E}_q)
=
\arccos\left(
\min_{i\in[m]}
(\mathbf{u}^{\star})^\top\mathbf{v}_i
\right),
\label{eq:reported_spread}
\end{equation}
which ensures that the reported cap covers the complete gold set.

\paragraph{Connection to top-$K$ retrieval.}
For the learned query vector, define
\begin{equation}
r_q
=
\max_{i\in[m]}
\arccos(\mathbf{u}_q^\top\mathbf{v}_i).
\label{eq:query_radius}
\end{equation}
Since $\rho(\mathcal{E}_q)$ is minimized over all unit directions,
$r_q\geq\rho(\mathcal{E}_q)$. Aligning the query with a minimum-radius center
would minimize its worst-case distance to the gold passages. However, this
need not maximize Recall@$K$, because the spread objective does not consider
the locations of distractors.

Let
\begin{equation}
C_q
=
\left|
\left\{
d_j\in\mathcal{D}\setminus\mathcal{E}_q:
\arccos(\mathbf{u}_q^\top\mathbf{v}_j)<r_q
\right\}
\right|
\label{eq:distractor_count}
\end{equation}
be the number of distractors ranked ahead of the least similar gold passage.
Ignoring score ties,
\begin{equation}
\operatorname{Recall@}K(q)=1
\quad\Longleftrightarrow\quad
C_q\leq K-m.
\label{eq:complete_retrieval}
\end{equation}
Evidence spread therefore captures the minimum geometric coverage burden
imposed on a single query vector. Actual retrieval additionally depends on
the learned query direction and distractor competition, so large spread is
not by itself sufficient for retrieval failure.
\begin{figure}[t]
  \centering
  \includegraphics[width=0.85\columnwidth]
  {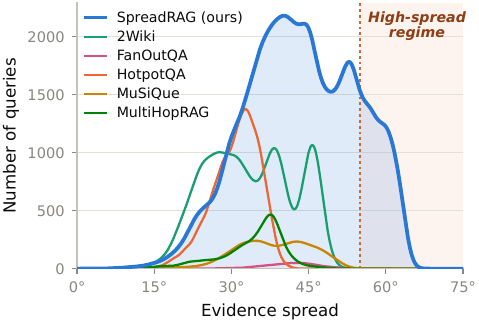}
  \caption{\textbf{\texttt{SpreadRAG} covers the high-spread regime.}
  Query counts across evidence-spread bins.
  Existing benchmarks concentrate at low-to-moderate spread and contain
  few examples in the shaded high-spread region
  ($\rho(\mathcal{E}_q)\geq55^\circ$). In contrast, \texttt{SpreadRAG}
  retains compact cases while providing substantial coverage of the upper
  tail, enabling evaluation across a broader range of evidence geometries.}
  \label{fig:benchmark-spread-coverage}
\end{figure}

\begin{figure*}[t]
  \centering
  \includegraphics[width=\textwidth]{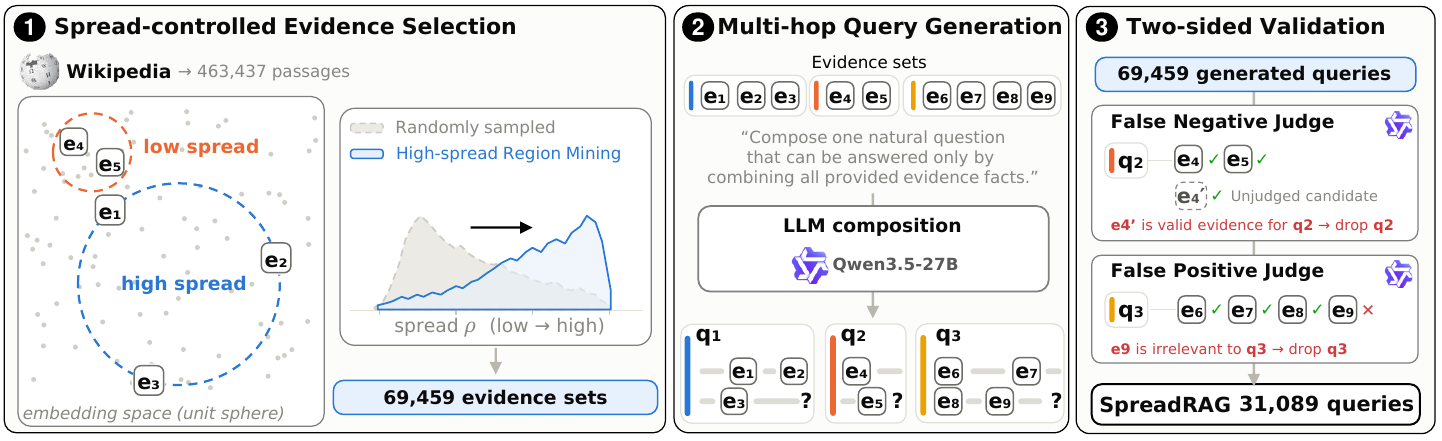}
  \caption{\textbf{Constructing \texttt{SpreadRAG} in three steps.}
  \textbf{Step~1} selects passage sets with broad spread variation within
  each evidence count, combining random sampling with high-spread mining.
  \textbf{Step~2} expresses each fixed evidence set as a coherent, natural
  multi-hop question requiring all selected passages.
  \textbf{Step~3} removes queries with valid but unlabeled evidence or
  labeled passages that do not support the question. Rejected examples are
  discarded rather than repaired.}
  \label{fig:spreadrag-pipeline}
\end{figure*}

\section{Constructing SpreadRAG}
\label{sec:spreadrag}

\texttt{SpreadRAG} is designed for controlled analysis of the
spread--recall relationship. Rather than reproducing the natural distribution
of existing benchmarks, it provides broad variation in
$\rho(\mathcal{E}_q)$ (Eq.~\eqref{eq:spread}) within each evidence count
$m=|\mathcal{E}_q|$. This design supports comparisons across spread levels
while holding the number of required passages fixed.

The benchmark contains \textbf{31{,}089} queries over a fixed
$369{,}281$-passage corpus. Each query is paired with
$m\in\{2,\ldots,7\}$ gold passages drawn from distinct Wikipedia articles.
As summarized in Figure~\ref{fig:spreadrag-pipeline}, construction proceeds
in three stages: geometry-based passage-set selection, multi-hop query
generation, and two-sided evidence validation. Passage selection uses neither
query text nor retrieval outcomes, and later stages do not modify the selected
evidence geometry.

\subsection{Step 1: Spread-Controlled Evidence Selection}
\label{sec:spreadrag:spread}

We process the \texttt{20231101.en} Wikipedia snapshot by removing
boilerplate and short pages and chunking articles at paragraph boundaries,
yielding $463{,}437$ passages. A curated 400-topic taxonomy provides a
diverse source pool, while article identity is used to enforce at most one
passage per evidence set and to support the later audit of same-article
alternatives. After exact- and near-duplicate canonicalization, the released
gold passages and retained distractors form the fixed
$369{,}281$-passage evaluation corpus.

We embed eligible passages using Qwen3-Embedding-4B and construct candidate
sets separately for each $m$. Uniform random sampling yields few highly
dispersed sets, whereas selecting only the most dispersed sets would remove
compact controls and narrow the benchmark to extreme cases. We therefore
combine random sampling with high-spread mining and stratify selection within
each evidence count. This procedure produces $69{,}459$ provisional evidence
sets without using query text or retrieval performance.

The selected sets span approximately $2^\circ$--$64^\circ$, with a
5th--95th-percentile range of about $25^\circ$ within every $m$. The
attainable upper range nevertheless increases with evidence count, from
approximately $48^\circ$ at $m=2$ to $64^\circ$ at $m=7$. After validation,
$\mathrm{corr}(\rho,m)=0.54$; accordingly, our primary analyses compare
spread levels within fixed values of $m$ rather than treating pooled spread
as independent of evidence count.

Figure~\ref{fig:benchmark-spread-coverage} compares the resulting distribution
with existing multi-hop benchmarks under the same encoder. Existing datasets
contain few queries beyond $\rho\approx45^\circ$ and are nearly empty above
$55^\circ$. In contrast, \texttt{SpreadRAG} retains both compact examples
and substantial coverage of the high-spread regime, enabling matched-$m$
comparisons across a wider geometric range.

\subsection{Step 2: Multi-Hop Query Generation}
\label{sec:spreadrag:qgen}

For each selected passage set, Qwen3.5-27B generates one natural,
self-contained question whose answer requires combining facts supported by
all $m$ passages. The prompt asks the model to express the passages as a
single coherent information need rather than mechanically concatenating
their facts or listing independent sub-questions. It also instructs the model
to preserve the specific entities, relations, and qualifiers supported by the
evidence.

This formulation is intended to make the resulting question read as an
ordinary information-seeking query, without exposing the number or structure
of its source passages. An automatic validator rejects malformed outputs,
flat enumerations, and questions that can be answered by treating each passage
as an independent item. These checks favor compositional questions whose
evidence requirements are integrated into a unified semantic request.

Because passage-set selection precedes query generation, the generated wording
cannot alter $m$ or the construction-time value of
$\rho(\mathcal{E}_q)$. Query generation therefore adapts a natural question
to a fixed evidence set rather than selecting evidence to match a generated
query. The selected passages serve as the provisional gold set for the final
validation stage.

\subsection{Step 3: Two-Sided Validation}
\label{sec:spreadrag:audit}

Generated questions may introduce two complementary evidence-label errors.
A valid passage omitted from the gold set would be counted as an incorrect
retrieval, whereas a labeled passage that does not support the question would
make complete gold-set retrieval an invalid target. We refer to these cases as
evidence-label \emph{false negatives} and \emph{false positives},
respectively, and validate each query in both directions.

The false-negative judge searches outside the provisional gold set for valid
but unlabeled alternatives, with particular attention to sibling passages
from the same article. An alternative is accepted only when it supports the
specific fact requested from the corresponding gold passage, including its
relevant entities, relations, and qualifiers; topical similarity alone is
insufficient. The false-positive judge separately examines every labeled
passage and rejects a query when any passage is irrelevant, fails to support
the requested fact, or refers to an incorrect entity instance, year, edition,
or scope.

A query is discarded when either judge confirms an error. We do not repair
rejected examples by rewriting the question or modifying its evidence set,
since doing so could change the geometry established during passage
selection. This two-sided validation leaves the \textbf{31{,}089} released
queries. Because evidence selection is independent of retrieval scores and
validation only removes invalid examples, no stage adapts the benchmark to
the rankings of an evaluated retriever.
\newpage
\section{Empirical Analysis}
\label{sec:empirical-analysis}

We evaluate whether evidence spread is associated with lower retrieval recall,
whether this relationship strengthens as the distractor corpus grows, and
whether model-side or multi-query interventions reduce the resulting gap. We
then examine whether missing passages propagate to answer generation.

\paragraph{Experimental setup.}
Unless stated otherwise, experiments use all $31{,}089$ \texttt{SpreadRAG}
queries and the full corpus of $369{,}281$ passages, with
$m=|\mathcal{E}_q|\in\{2,\ldots,7\}$ (mean $4.24$). We score every passage
exactly rather than using an approximate nearest-neighbor index, so Recall@$K$
reflects the ranking induced by the retriever without approximation error.
Qwen3-Embedding-4B\cite{zhang2025qwen3embedding} is the default dense encoder. We replicate the main trends
with Nemotron-3-Embed-1B\cite{nvidia2026nemotron3embed1b}, which was not used in benchmark construction;
additional 8 embedding models are reported in the appendix. For analyses of a
single encoder, we report angular spread in degrees. For comparisons across
encoders, we use equal-count spread percentiles to account for differences in
absolute angular scale.

\subsection{Retrieval Performance Across Evidence Spread}
\label{sec:exp-diagnosis}

\begin{figure}[t]
  \centering
  \includegraphics[width=0.6\columnwidth]
  {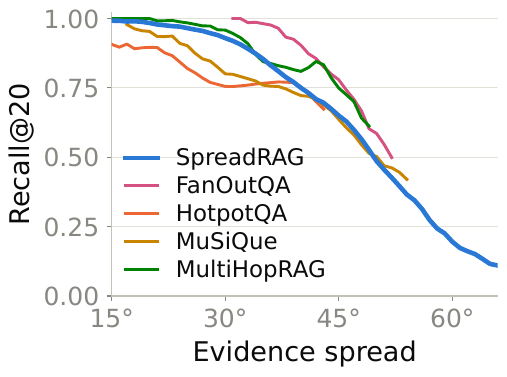}
  \caption{\textbf{Recall declines with evidence spread across benchmarks.}
  Recall@20 decreases with evidence spread within \texttt{SpreadRAG} and
  existing multi-hop benchmarks. \texttt{SpreadRAG} extends this analysis into
  a high-spread regime that existing datasets scarcely cover.}
  \label{fig:spread-recall-bench}
\end{figure}

\paragraph{Evidence spread across benchmarks.}
Figure~\ref{fig:spread-recall-bench} shows a consistent negative relationship
between evidence spread and Recall@20 within each benchmark. Because the
datasets differ in query style, corpus composition, and overall difficulty, we
do not compare their absolute recall levels or the magnitudes of their declines.
The relevant comparison is within each dataset: under the same retriever,
queries with more dispersed gold passages recover a smaller fraction of the
required passages within a fixed top-$K$ budget. Existing benchmarks establish
this pattern in naturalistic data, while \texttt{SpreadRAG} provides dense
coverage of the high-spread range in which prior datasets offer little
resolution.

\begin{figure}[t]
  \centering
  \includegraphics[width=0.6\columnwidth]
  {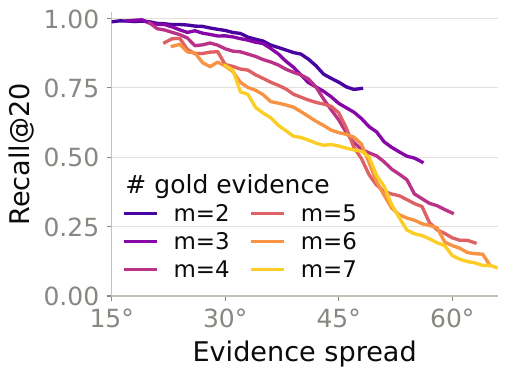}
  \caption{\textbf{The spread--recall relationship persists at fixed evidence
  count.}
  Recall@20 decreases with evidence spread for every fixed number of gold
  passages $m$, showing that the trend is not explained solely by larger gold
  sets.}
  \label{fig:spread-recall-m}
\end{figure}

\paragraph{Evidence spread at fixed evidence count.}
A potential confound is that larger gold sets are both harder to retrieve and
more likely to have high spread. Figure~\ref{fig:spread-recall-m} controls for
this factor by analyzing each evidence count separately. Recall@20 declines
with spread for every $m\in\{2,\ldots,7\}$, showing that the trend is not an
artifact of high-spread groups containing more gold passages. Evidence count
remains an additional source of difficulty, but does not explain the
spread--recall relationship. The broad within-$m$ coverage of
\texttt{SpreadRAG} enables this matched-count comparison.

\begin{figure}[t]
  \centering
  \includegraphics[width=0.98\columnwidth]
  {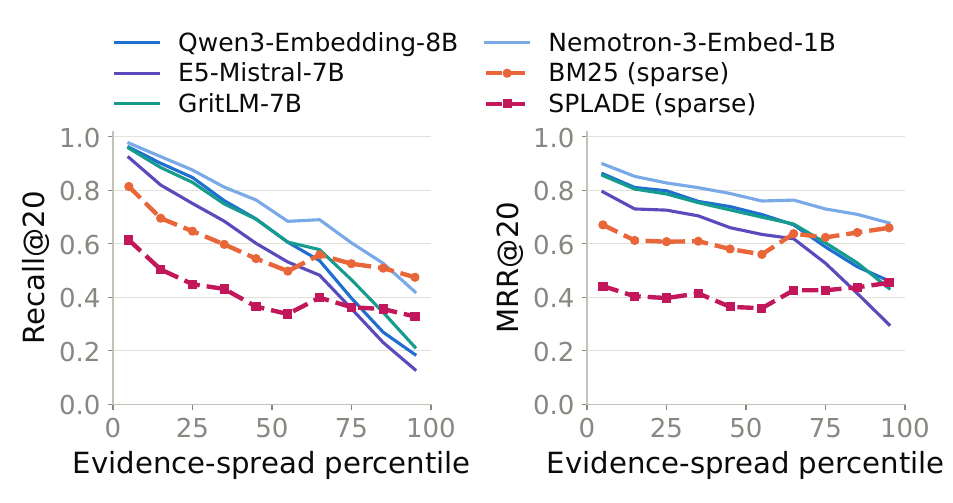}
  \caption{\textbf{Dense retrievers are more sensitive to evidence spread than
  sparse retrievers.}
  For each dense model, bins are defined using the mean spread assigned by the
  \emph{other} embedding models; sparse models use the mean across all dense
  models. The percentile axis accounts for differences in absolute spread
  scale, and no dense curve is evaluated using its own geometry.}
  \label{fig:exp-dense-sparse}
\end{figure}

\paragraph{Dense and sparse retrieval.}
The spread--recall trend could reflect generic query difficulty rather than a
limitation of single-vector retrieval. To separate these explanations, we
compare dense retrievers with sparse methods that do not compress the query
into one dense vector. We also avoid measuring a dense model against its own
embedding geometry: each dense retriever is binned using the mean spread
assigned by the other dense encoders, while BM25 and SPLADE use the mean across
all dense encoders. Spread is reported on an equal-count percentile axis.

Figure~\ref{fig:exp-dense-sparse} compares four dense retrievers:
Qwen3-Embedding-8B \cite{zhang2025qwen3embedding},
E5-Mistral-7B \cite{wang2024improving},
GritLM-7B \cite{muennighoff2025gritlm}, and
Nemotron-3-Embed-1B \cite{nvidia2026nemotron3embed1b}.
We compare them with BM25 \cite{robertson2009bm25} and
SPLADE \cite{formal2021splade}. From the lowest to the highest spread bin,
Recall@20 drops by $0.48$--$0.70$ for dense models
($0.931\!\rightarrow\!0.228$ for Qwen3-Embedding-8B), compared with
$0.22$--$0.26$ for sparse models
($0.755\!\rightarrow\!0.492$ for BM25). The sparse retrievers overtake all
dense models in the highest spread bins.

The contrast is larger for MRR@20. BM25 and SPLADE decrease by only $0.009$
and $0.023$, respectively, whereas dense models decrease by
$0.18$--$0.41$. The substantially steeper decline for dense retrievers is
consistent with single-vector compression being an important source of spread
sensitivity, rather than generic query difficulty alone. The same trend
appears across the tested dense encoders from $1$B to $8$B parameters.

\subsection{Distractor Competition Amplifies Spread Sensitivity}
\label{sec:exp-scaling}

Evidence spread characterizes the coverage required to retrieve the complete
gold set, but does not by itself imply retrieval failure. Its effect depends
on how many distractors compete for the fixed top-$K$ budget. To isolate this
factor, we hold the queries and gold passages fixed, retain all gold passages,
and increase corpus size by subsampling only distractors. We report expected
Recall@10 at each corpus size.

\begin{figure}[t]
  \centering
  \includegraphics[width=0.75\columnwidth]
  {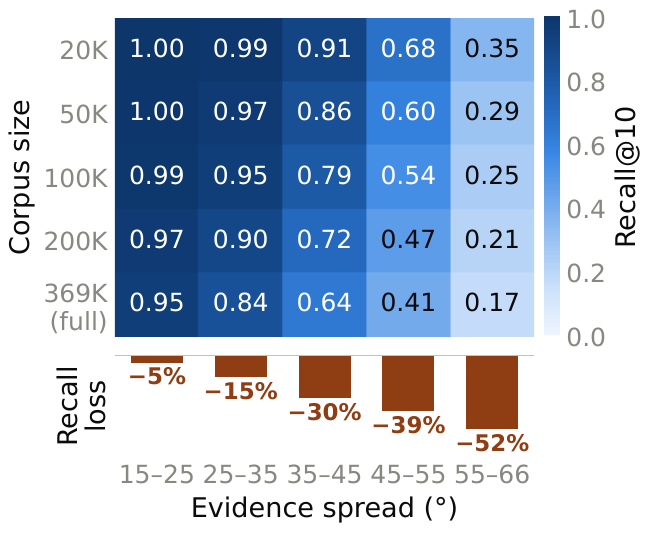}
  \caption{\textbf{Distractor growth disproportionately harms high-spread
  queries.}
  Cells show expected Recall@10 as the corpus grows while all gold passages
  are retained and only distractors are subsampled. The bottom strip reports
  the relative recall loss from $20$K passages to the full $369$K corpus.}
  \label{fig:exp-scaling}
\end{figure}

Figure~\ref{fig:exp-scaling} shows that Recall@10 decreases across all spread
bands as the corpus grows, but substantially more for high-spread queries.
From $20$K to $369$K passages---an approximately $18\times$ increase---the
relative recall loss rises from $5\%$ in the lowest-spread band to $52\%$ in
the highest. Nemotron-3-Embed-1B shows the same pattern, with losses increasing
from $1.3\%$ to $39.0\%$.

Because only the distractor population changes, this experiment shows that
corpus scale amplifies the cost of broad gold-set coverage. Evaluations on
small corpora may therefore understate the single-vector bottleneck, which is
likely to be more pronounced in large-scale retrieval settings.

\subsection{Model-Side and Multi-Query Interventions}
\label{sec:exp-interventions}

We compare methods that retain a single first-stage query vector with query
decomposition, which distributes retrieval across multiple vectors. All
retrieval-interface experiments use the same queries, corpus, and
Qwen3-Embedding-4B first-stage encoder. \textsc{Dense} issues one query vector,
while \textsc{Dense+Rerank} rescores its top-$100$ candidates using an 8B
cross-encoder. \textsc{QD}($n$) generates $n$ sub-queries, independently
searches the full corpus for each, and fuses passage scores by their maximum
\cite{min2019decomp,trivedi2023ircot}. The reranked variants rescore the fused
top-$100$ candidates.

Because \textsc{QD}($n$) performs $n$ full-corpus searches, these comparisons
are not compute-matched. They test whether distributing retrieval across
multiple query vectors reduces spread sensitivity, rather than whether it
provides the same efficiency as single-vector retrieval.

\begin{table}[t]
  \centering
  \small
  \begin{tabular}{@{}lcccc@{}}
    \toprule
    Interface & mean & low & high & drop \\
    \midrule
    Dense           & $0.632$ & $\mathbf{0.938}$ & $0.236$ & $0.702$ \\
    Dense+Rerank    & $0.629$ & $0.934$ & $0.246$ & $0.688$ \\
    QD (3 sub-q)    & $0.538$ & $0.778$ & $0.377$ & $0.401$ \\
    QD (3)+Rerank   & $0.585$ & $0.865$ & $0.363$ & $0.502$ \\
    QD (7 sub-q)    & $0.675$ & $0.818$ & $\mathbf{0.628}$ & $\mathbf{0.191}$ \\
    QD (7)+Rerank   & $\mathbf{0.699}$ & $0.891$ & $0.554$ & $0.337$ \\
    \bottomrule
  \end{tabular}
  \caption{\textbf{Recall@20 by retrieval interface.}
  \emph{Low} and \emph{high} denote the bottom and top two evidence-spread
  deciles, respectively; \emph{drop} is their difference. QD($n$) issues $n$
  sub-queries.}
  \label{tab:exp-interfaces}
\end{table}

\paragraph{Query decomposition and reranking.}
Mean recall obscures a clear tradeoff across spread levels.
\textsc{Dense} performs best at low spread ($0.938$) but reaches only $0.236$
at high spread. \textsc{QD}(7) reduces low-spread recall to $0.818$ but raises
high-spread recall to $0.628$. Increasing the sub-query budget from three to
seven reduces the low-to-high drop from $0.401$ to $0.191$ without changing
the underlying encoder. Multi-query retrieval can therefore reduce
spread-related degradation, although it requires additional searches.

Reranking has limited or mixed effects. For the dense baseline, reranking
leaves mean recall nearly unchanged
($0.632\!\rightarrow\!0.629$) and only slightly improves high-spread recall
($0.236\!\rightarrow\!0.246$), since it cannot recover gold passages missing
from the first-stage candidate set. For \textsc{QD}(7), reranking increases
mean Recall@20 from $0.675$ to $0.699$ but lowers high-spread recall from
$0.628$ to $0.554$, widening the spread gap. Better pointwise ordering does
not therefore guarantee better coverage of a multi-passage gold set.

\begin{figure}[t]
  \centering
  \includegraphics[width=0.70\columnwidth]
  {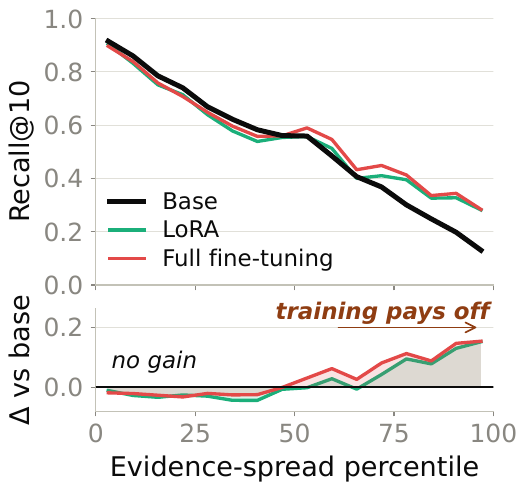}
  \caption{\textbf{Fine-tuning shifts gains toward high-spread queries.}
  Top: Recall@10 against the percentile of base-encoder evidence spread.
  Bottom: paired change relative to the frozen base encoder. LoRA and full
  fine-tuning improve high-spread retrieval but leave a substantial
  low-to-high-spread decline.}
  \label{fig:exp-finetuning}
\end{figure}

\paragraph{Fine-tuning.}
Starting from Qwen3-Embedding-4B, we use a spread-stratified $70/10/20$
train/dev/test split containing $21{,}759$, $3{,}110$, and $6{,}220$ queries.
LoRA \cite{hu2022lora}, with rank $16$ applied to attention projections, and
full fine-tuning use the same multi-positive contrastive objective
\cite{khosla2020supcon}. Both update the query and passage encoders and require
re-embedding the full corpus. Because training changes the embedding geometry,
Figure~\ref{fig:exp-finetuning} indexes every curve by the
\emph{base}-encoder spread percentile.

Mean Recall@10 increases from $0.527$ to $0.545$ with LoRA and to $0.560$ with
full fine-tuning. The gains concentrate at higher spread, while
$22$--$26\%$ of test queries perform worse than with the frozen encoder. The
relative decline from the lowest to the highest spread bin remains at least
$68\%$, compared with $86\%$ for the base model.

Full fine-tuning reduces the mean gold-set cap radius from
$44.0^\circ$ to $22.2^\circ$, but Recall@10 improves by only $0.033$.
Contracting the gold-passage geometry is therefore insufficient by itself;
the gold passages must also improve relative to nearby distractors. The tested
fine-tuning methods provide modest gains but leave a substantial
spread-related gap.

\subsection{Impact of Missing Evidence on Answer Generation}
\label{sec:exp-end-to-end}

We examine whether retrieval failures at high evidence spread affect answer
generation. For each query, we identify one required claim per gold passage
and measure \emph{required-claim coverage}, defined as the fraction expressed
by Qwen3.6-27B and Gemma-4-31B-it. \textsc{Closed Book} provides no context,
each retrieved condition provides the top-$10$ passages from the corresponding
retriever, and \textsc{Gold Context} provides all gold passages in randomized
order. A fixed Qwen3.6-27B judge evaluates the outputs
\cite{zheng2023judging}.

\begin{table}[t]
  \centering
  \scriptsize
  \setlength{\tabcolsep}{3.0pt}
  \renewcommand{\arraystretch}{1.05}
  \begin{tabular}{@{}llccc@{}}
    \toprule
    & & \multicolumn{2}{c}{Coverage $\uparrow$} & \\
    \cmidrule(lr){3-4}
    Answer model & Context & Low & High & L$-$H \\
    \midrule
    \multirow{5}{*}{Qwen3.6-27B}
      & Closed Book                 & $0.125$ & $0.114$ & $0.011$ \\
      & Retrieved (Nemotron-3)      & $0.673$ & $0.540$ & $0.133$ \\
      & Retrieved (Qwen3-Embedding) & $0.653$ & $0.282$ & $0.371$ \\
      & Retrieved (EmbeddingGemma)  & $0.624$ & $0.364$ & $0.260$ \\
      & Gold Context                & $0.858$ & $0.918$ & $-0.060$ \\
    \midrule
    \multirow{5}{*}{Gemma-4-31B-it}
      & Closed Book                 & $0.124$ & $0.123$ & $0.001$ \\
      & Retrieved (Nemotron-3)      & $0.661$ & $0.532$ & $0.129$ \\
      & Retrieved (Qwen3-Embedding) & $0.639$ & $0.277$ & $0.362$ \\
      & Retrieved (EmbeddingGemma)  & $0.621$ & $0.358$ & $0.263$ \\
      & Gold Context                & $0.828$ & $0.895$ & $-0.067$ \\
    \bottomrule
  \end{tabular}
    \caption{\textbf{High evidence spread reduces required-claim coverage
    under retrieved context.}
    Coverage is the fraction of required claims expressed in the answer; higher
    is better. Low and High denote the bottom and top $20\%$ of spread within
    each evidence count, and L$-$H is their signed difference. Retrieved contexts
    use the top-$10$ passages from Nemotron-3-Embed-1B, Qwen3-Embedding-4B, or
    EmbeddingGemma; Gold Context provides all gold passages.}
  \label{tab:rag-answer-coverage}
\end{table}

Across all queries, retrieved context yields $0.459$--$0.562$ coverage,
compared with $0.855$--$0.885$ under gold context and $0.106$--$0.109$
without context. Table~\ref{tab:rag-answer-coverage} shows little difference
between low- and high-spread groups under closed-book and gold-context
conditions. Coverage declines under every retrieved condition. The
low-to-high drop is $0.129$--$0.133$ for N3, $0.362$--$0.371$ for Q3, and
$0.260$--$0.263$ for EG. Evidence Recall@10 shows the same ordering, with
relative losses of $24.2\%$ for N3, $60.5\%$ for Q3, and $46.0\%$ for EG.
The answer-level decline thus tracks each retriever's sensitivity to evidence
spread.

When a claim's source passage is absent from the retrieved top-$10$, the claim
is expressed in only $1.5$--$1.8\%$ of cases, compared with
$83.6$--$85.2\%$ when the passage is present. A claim-weighted decomposition
attributes $93$--$97\%$ of the gold-to-retrieved coverage gap to missing
source passages. Generated claims have a contextual support rate of
$0.998$--$0.999$, and only $0.6$--$1.9\%$ of answers contain an unsupported
claim. Retrieval failures at high spread thus appear mainly as omitted answer
content.
\section{Conclusion}
\label{sec:conclusion}

We introduced \emph{evidence spread}, the minimum angular radius needed to
cover a query's gold passages, as a geometric difficulty axis for
multi-evidence retrieval. To our knowledge, this work is the first to isolate
the geometry of the complete evidence set as an instance-level retrieval
challenge, construct a benchmark controlled along this axis, and
systematically examine its effects across retrieval methods, corpus scales,
and downstream generation. Across existing benchmarks and
\texttt{SpreadRAG}, Recall@$K$ declines with spread even at fixed evidence
count, with a steeper decline for dense single-vector retrievers than for
sparse methods.

\texttt{SpreadRAG} enables controlled evaluation in the high-spread regime
that existing benchmarks scarcely cover. Fine-tuning provides modest gains
and reranking has limited or mixed effects, whereas query decomposition
improves robustness by distributing coverage across multiple searches.
Distractor scaling shows that this bottleneck becomes more pronounced as the
corpus grows, while downstream evaluation finds that missing source passages
account for most omitted answer claims. Together, these results establish
evidence spread as an important but previously underexamined axis for
evaluating retrieval systems beyond aggregate Recall@$K$. We release
\texttt{SpreadRAG} with per-query spread annotations to support further study.
\newpage
\section{Acknowledgments}
This work was supported by the research fund of Hanyang University (HY-2026-3862).

\newpage
\section{Additional Retrieval Results}
\label{app:results}

This appendix provides additional retrieval results and implementation
details. We first test whether the spread effect in the main paper persists
when the corpus and queries are encoded by different dense retrievers in their
\emph{native} representation spaces. We evaluate Arctic-Embed-L,
E5-Mistral-7B, EmbeddingGemma-300M, LFM2.5-350M, Nemotron-3-Embed-1B, and
Qwen3-Embedding at 0.6B, 4B, and 8B parameters. For every encoder, we use
its native pooling rule and query/document formatting, embed the full
\texttt{SpreadRAG} corpus, and exactly score all corpus passages for each of
the $31{,}089$ queries. Thus, differences across panels reflect the encoder
and its geometry rather than approximate-index error.

\subsection{Cross-Model Robustness and Spread Agreement}
\label{app:cross-model-robustness}

Evidence spread is computed separately in each encoder's embedding space.
Consequently, raw angular degrees are not compared across models: each
low/high comparison uses that model's own bottom/top two spread deciles.
Table~\ref{tab:appendix-native-summary} gives the compact test of the main
claim. Every encoder shows a substantial decline in Recall@20 and nDCG@20 from low
to high spread; Nemotron-3-Embed-1B retains the most high-spread Recall@20 ($.456$),
but still drops $.497$ from its low-spread level. The finding is therefore
not specific to the default Qwen3-Embedding-4B encoder.

\begin{table*}[t]
\centering
\small
\begin{tabular}{@{}lccc ccc@{}}
\toprule
& \multicolumn{3}{c}{Recall@20} & \multicolumn{3}{c}{nDCG@20} \\
Model & low & high & drop & low & high & drop \\
\midrule
Arctic-Embed-L       & .888 & .155 & .733 & .748 & .146 & .602 \\
E5-Mistral-7B        & .583 & .067 & .516 & .443 & .060 & .383 \\
EmbeddingGemma-300M  & .920 & .240 & .680 & .790 & .227 & .563 \\
LFM2.5-350M          & .865 & .238 & .627 & .697 & .225 & .472 \\
Nemotron-3-Embed-1B  & .953 & .456 & .497 & .844 & .436 & .407 \\
Qwen3-Embedding-0.6B & .904 & .172 & .732 & .756 & .170 & .586 \\
Qwen3-Embedding-4B   & .938 & .236 & .702 & .803 & .222 & .581 \\
Qwen3-Embedding-8B   & .932 & .235 & .697 & .797 & .235 & .562 \\
\bottomrule
\end{tabular}
\caption{\textbf{High-spread degradation across native embedding models on
\texttt{SpreadRAG}.} Low and high denote the model-specific bottom and top
two evidence-spread deciles. Drop is low minus high. The pattern is present
for every evaluated encoder, while its magnitude varies by encoder.}
\label{tab:appendix-native-summary}
\end{table*}

\begin{figure*}[t]
\centering
\includegraphics[width=0.68\textwidth]{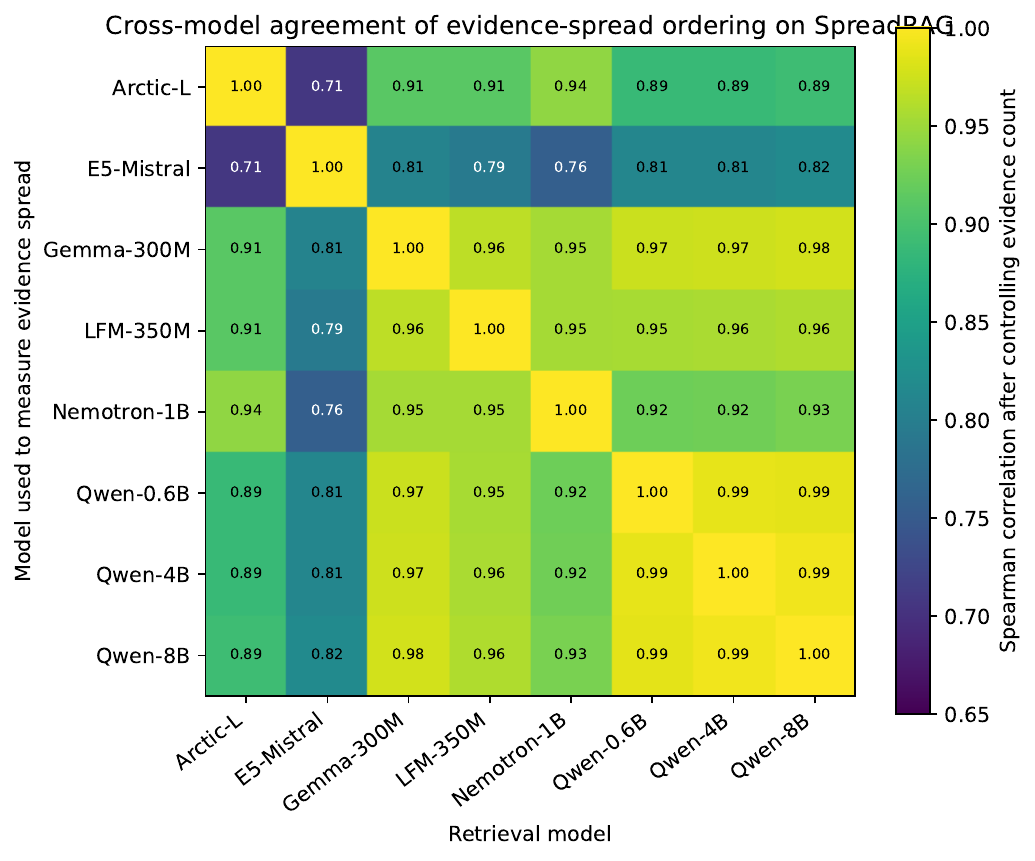}
\caption{\textbf{Cross-model agreement of evidence-spread orderings.} Each
cell is the Spearman correlation between pairwise spread orderings induced by
the row model and the column model after controlling for evidence count $m$.
The high off-diagonal agreement shows that the observed relationship is not
an artifact of using one particular encoder to define spread.}
\label{fig:appendix-cross-model-transfer}
\end{figure*}

Figure~\ref{fig:appendix-cross-model-transfer} asks a related robustness
question: do models agree on \emph{which} evidence sets are more spread out?
For every pair of encoders, it correlates their pairwise spread orderings after
controlling for evidence count $m$. The consistently high off-diagonal
correlations show that the spread signal is shared across model geometries,
rather than arising from an idiosyncratic spread definition.

\subsection{Benchmark Coverage}
\label{app:coverage}

\begin{figure*}[t]
\centering
\includegraphics[width=.24\textwidth]{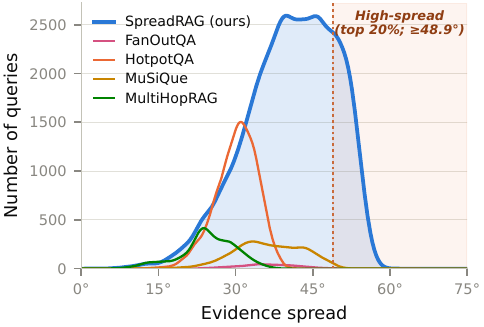}
\includegraphics[width=.24\textwidth]{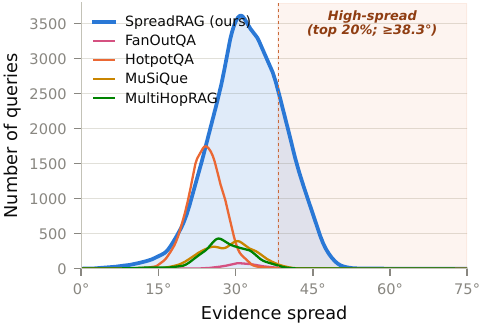}
\includegraphics[width=.24\textwidth]{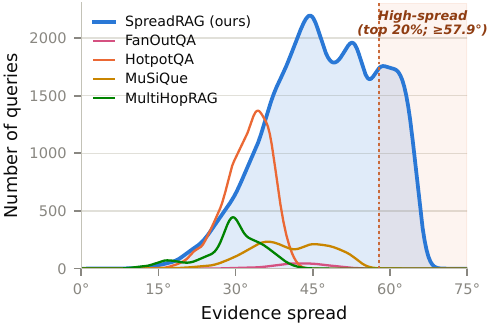}
\includegraphics[width=.24\textwidth]{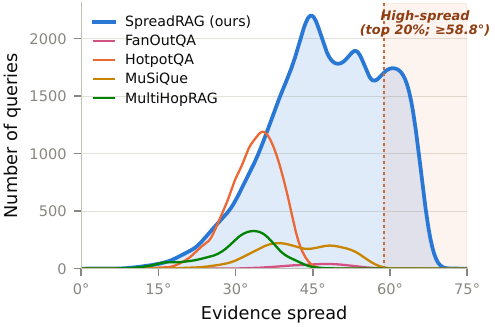}\\
\includegraphics[width=.24\textwidth]{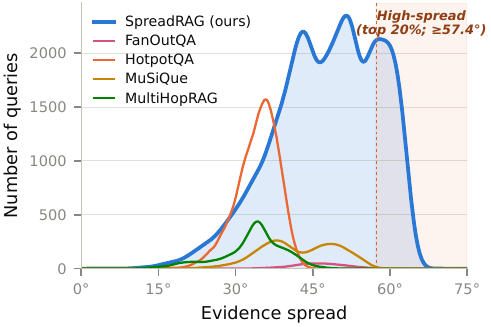}
\includegraphics[width=.24\textwidth]{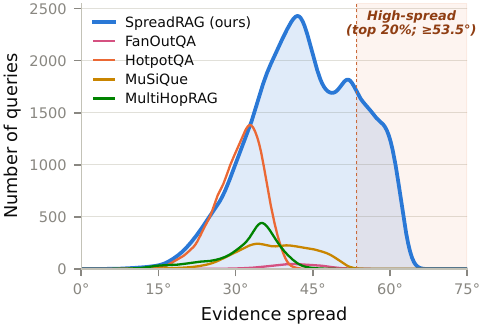}
\includegraphics[width=.24\textwidth]{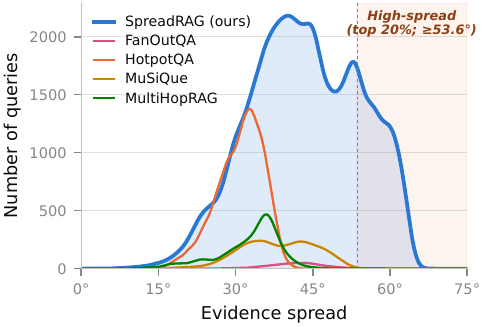}
\includegraphics[width=.24\textwidth]{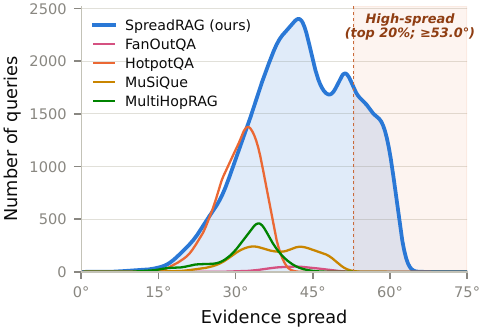}
\caption{\textbf{Benchmark coverage across native embedding models.} Columns
are ordered Arctic-Embed-L, E5-Mistral-7B, EmbeddingGemma-300M, LFM2.5-350M
(top row), then Nemotron-3-Embed-1B and Qwen3-Embedding 0.6B, 4B, and 8B
(bottom row).}
\label{fig:appendix-counts}
\end{figure*}

Figure~\ref{fig:appendix-counts} is a coverage diagnostic, not a performance
plot: it counts the queries from \texttt{SpreadRAG}, FanOutQA, HotpotQA,
MuSiQue, and MultiHopRAG at each model-specific spread range. It explains why
\texttt{SpreadRAG} is used for the controlled high-spread analysis: it has
substantial support in the high-spread region for every encoder, whereas the
external benchmarks often have few or no examples there. Their overlapping
ranges nevertheless provide an independent check that the within-benchmark
trend is not confined to the constructed dataset.

\subsection{Metric-Level Retrieval Results}
\label{app:curves}

\begin{figure*}[t]
\centering
\includegraphics[width=.24\textwidth]{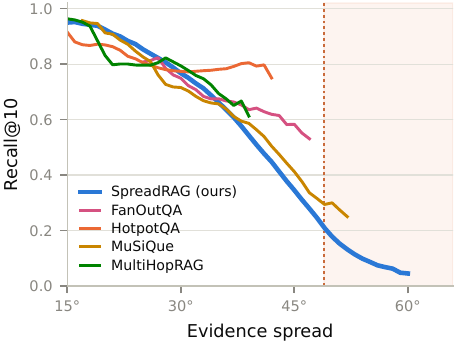}
\includegraphics[width=.24\textwidth]{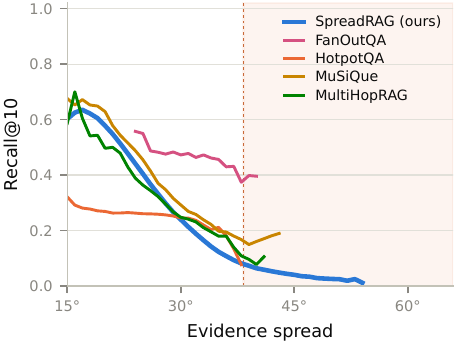}
\includegraphics[width=.24\textwidth]{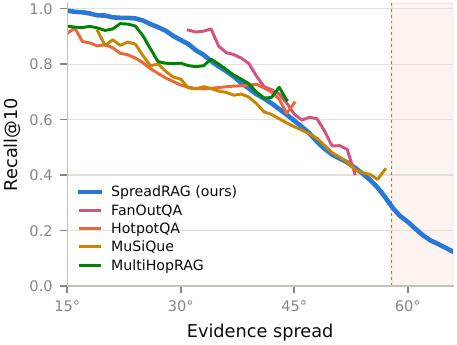}
\includegraphics[width=.24\textwidth]{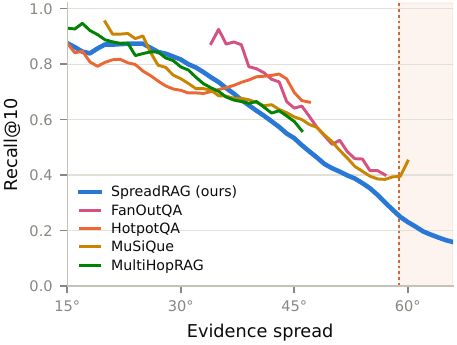}\\
\includegraphics[width=.24\textwidth]{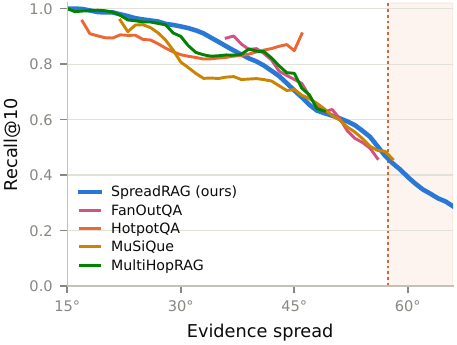}
\includegraphics[width=.24\textwidth]{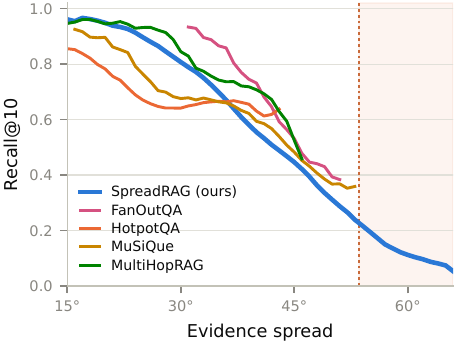}
\includegraphics[width=.24\textwidth]{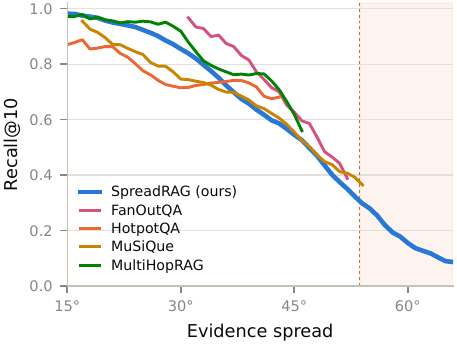}
\includegraphics[width=.24\textwidth]{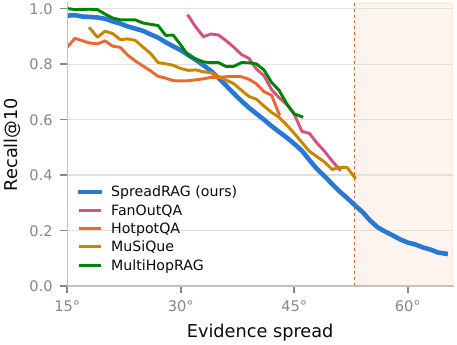}
\caption{\textbf{Recall@10 versus evidence spread for all native encoders.}
Panel order follows Figure~\ref{fig:appendix-counts}.}
\label{fig:appendix-recall10}
\end{figure*}

\begin{figure*}[t]
\centering
\includegraphics[width=.24\textwidth]{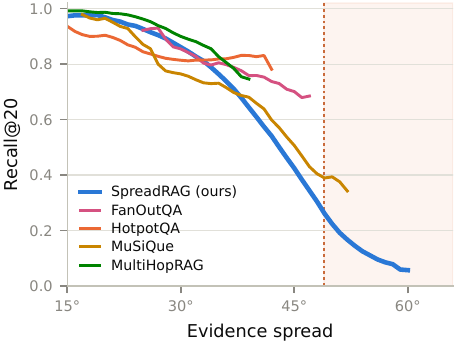}
\includegraphics[width=.24\textwidth]{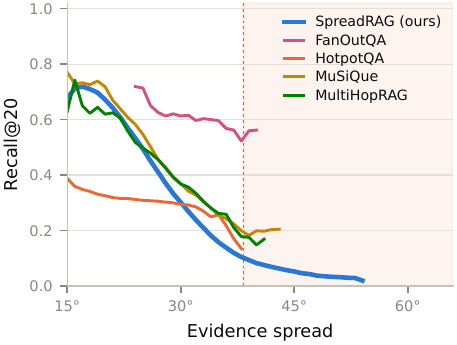}
\includegraphics[width=.24\textwidth]{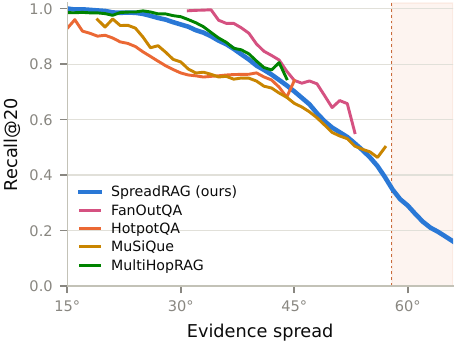}
\includegraphics[width=.24\textwidth]{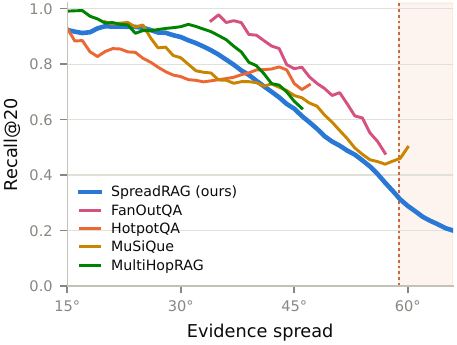}\\
\includegraphics[width=.24\textwidth]{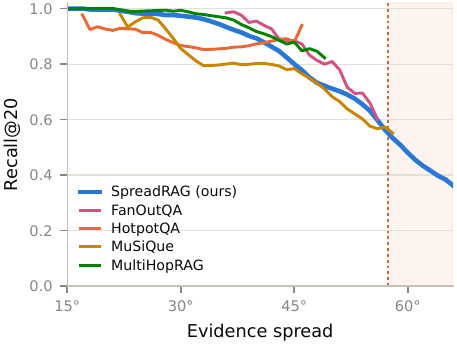}
\includegraphics[width=.24\textwidth]{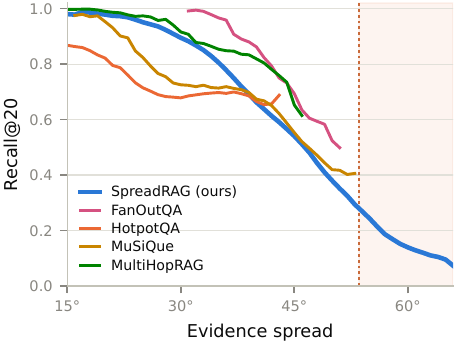}
\includegraphics[width=.24\textwidth]{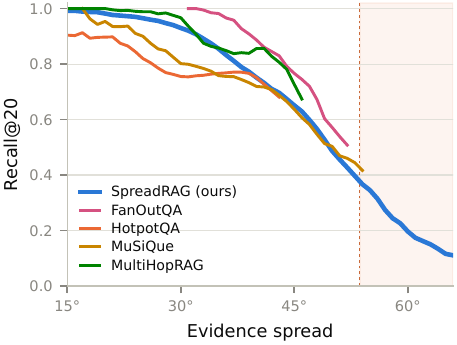}
\includegraphics[width=.24\textwidth]{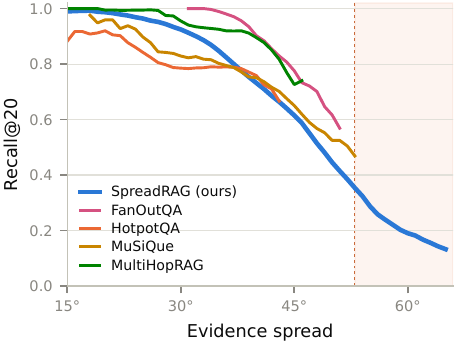}
\caption{\textbf{Recall@20 versus evidence spread for all native encoders.}}
\label{fig:appendix-recall20}
\end{figure*}

\begin{figure*}[t]
\centering
\includegraphics[width=.24\textwidth]{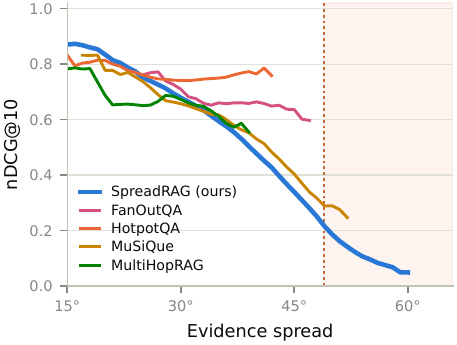}
\includegraphics[width=.24\textwidth]{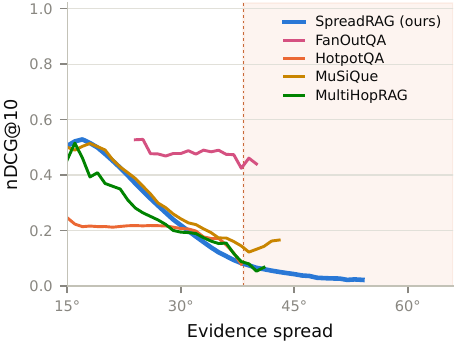}
\includegraphics[width=.24\textwidth]{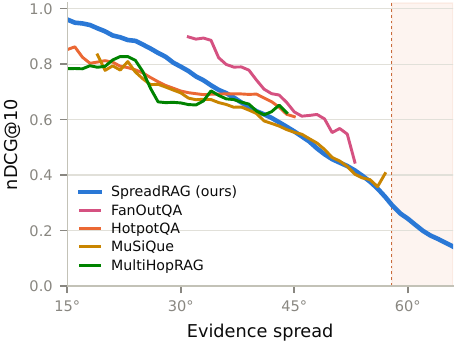}
\includegraphics[width=.24\textwidth]{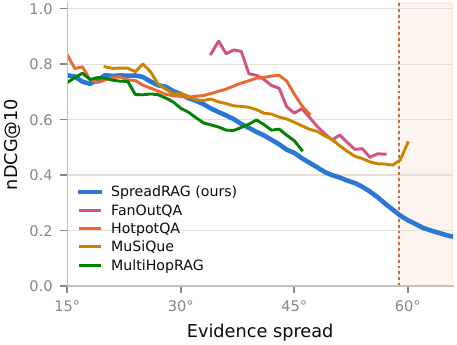}\\
\includegraphics[width=.24\textwidth]{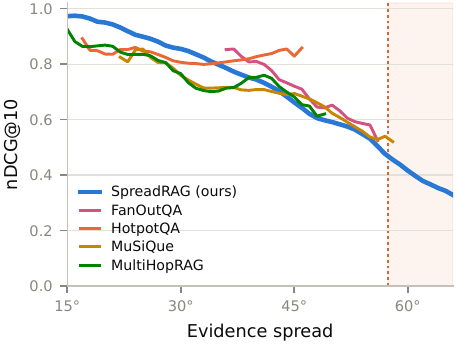}
\includegraphics[width=.24\textwidth]{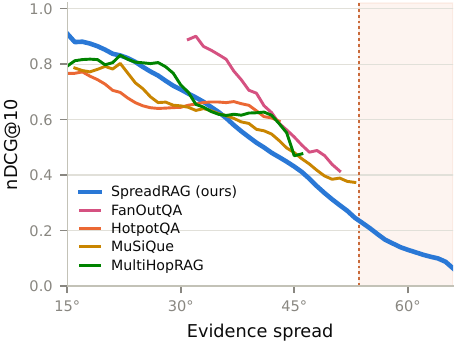}
\includegraphics[width=.24\textwidth]{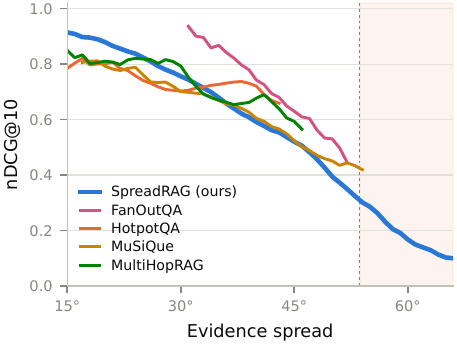}
\includegraphics[width=.24\textwidth]{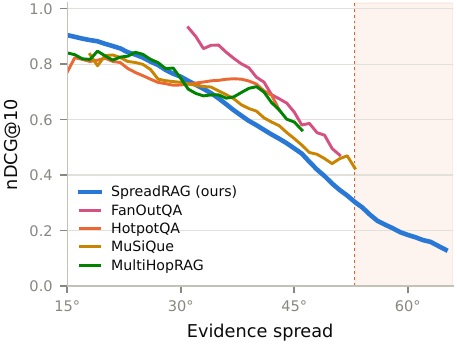}
\caption{\textbf{nDCG@10 versus evidence spread for all native encoders.}}
\label{fig:appendix-ndcg10}
\end{figure*}

\begin{figure*}[t]
\centering
\includegraphics[width=.24\textwidth]{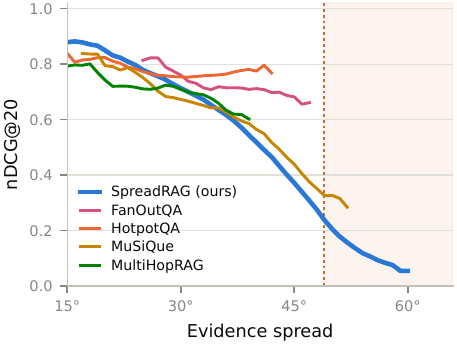}
\includegraphics[width=.24\textwidth]{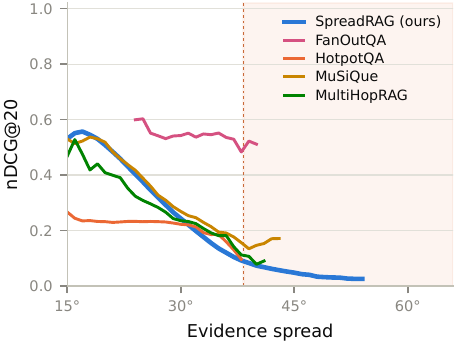}
\includegraphics[width=.24\textwidth]{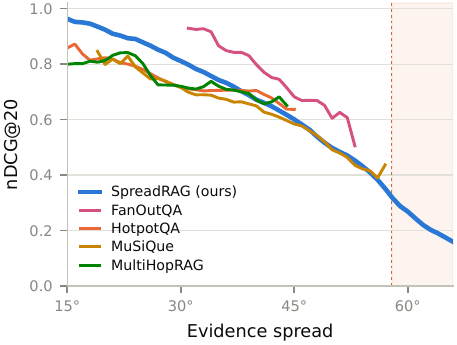}
\includegraphics[width=.24\textwidth]{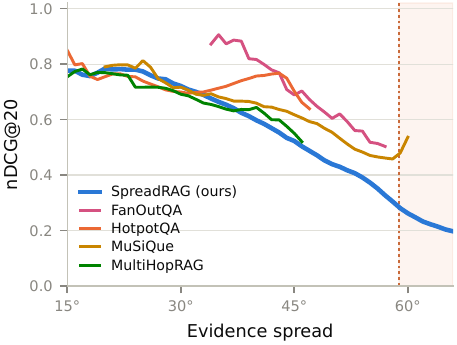}\\
\includegraphics[width=.24\textwidth]{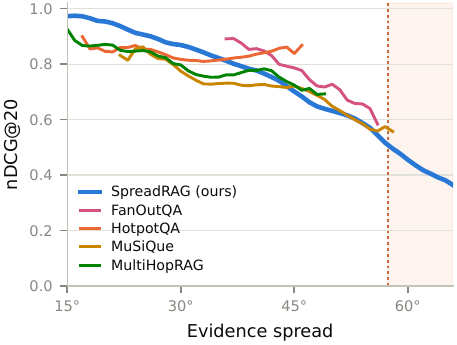}
\includegraphics[width=.24\textwidth]{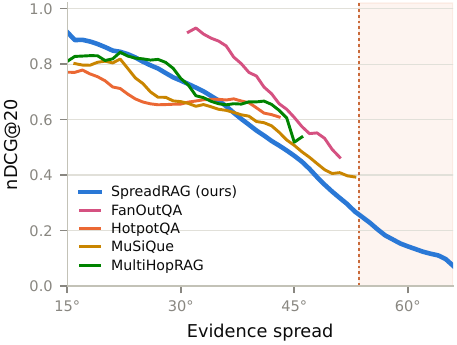}
\includegraphics[width=.24\textwidth]{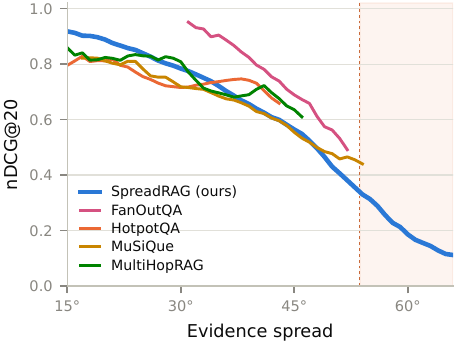}
\includegraphics[width=.24\textwidth]{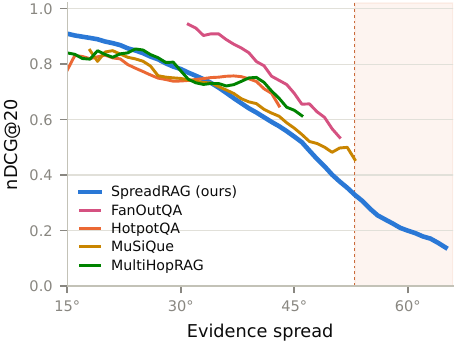}
\caption{\textbf{nDCG@20 versus evidence spread for all native encoders.}}
\label{fig:appendix-ndcg20}
\end{figure*}

\begin{figure*}[t]
\centering
\includegraphics[width=.24\textwidth]{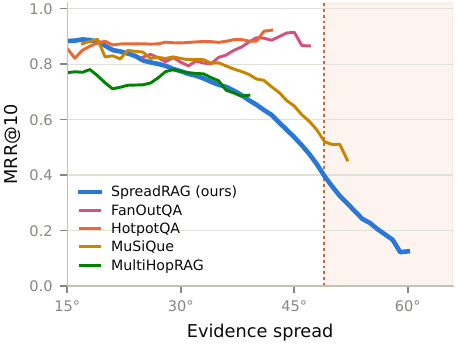}
\includegraphics[width=.24\textwidth]{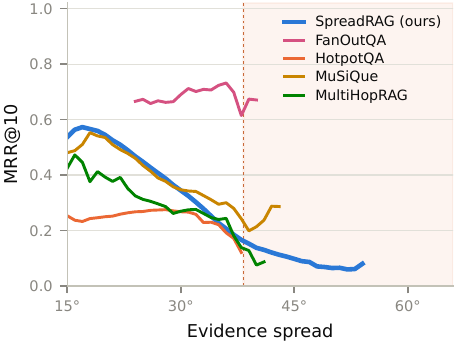}
\includegraphics[width=.24\textwidth]{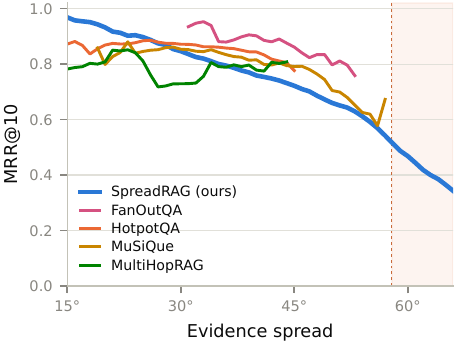}
\includegraphics[width=.24\textwidth]{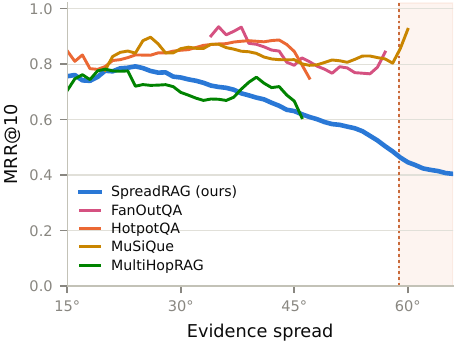}\\
\includegraphics[width=.24\textwidth]{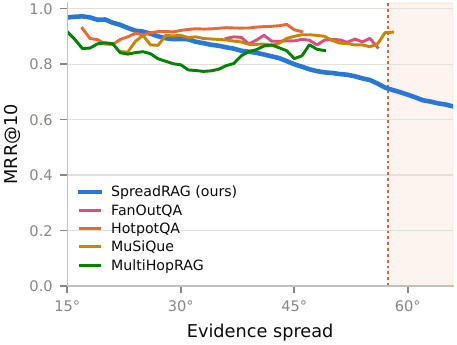}
\includegraphics[width=.24\textwidth]{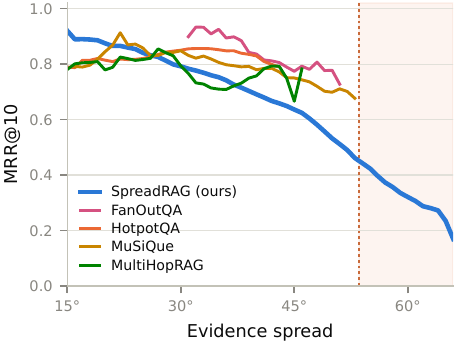}
\includegraphics[width=.24\textwidth]{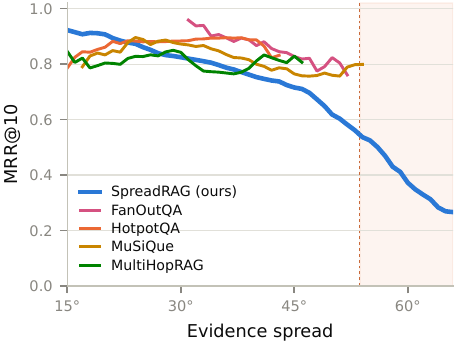}
\includegraphics[width=.24\textwidth]{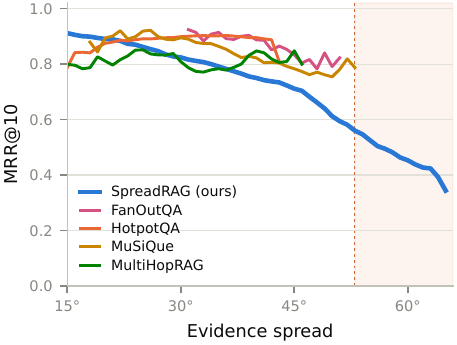}
\caption{\textbf{MRR@10 versus evidence spread for all native encoders.}}
\label{fig:appendix-mrr10}
\end{figure*}

\begin{figure*}[t]
\centering
\includegraphics[width=.24\textwidth]{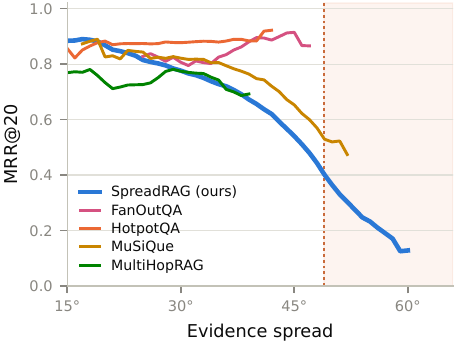}
\includegraphics[width=.24\textwidth]{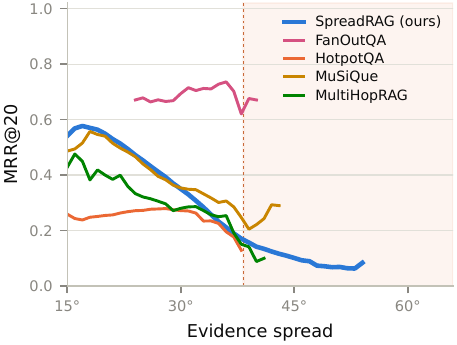}
\includegraphics[width=.24\textwidth]{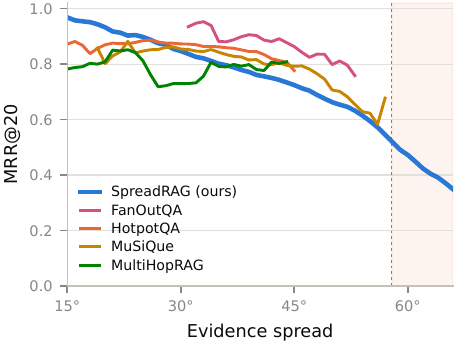}
\includegraphics[width=.24\textwidth]{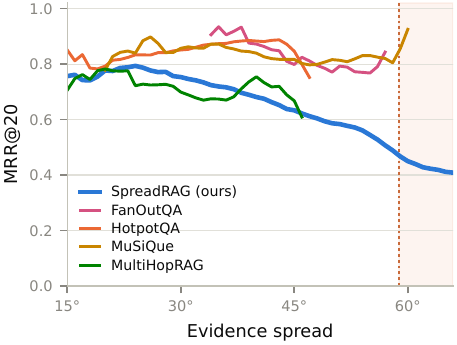}\\
\includegraphics[width=.24\textwidth]{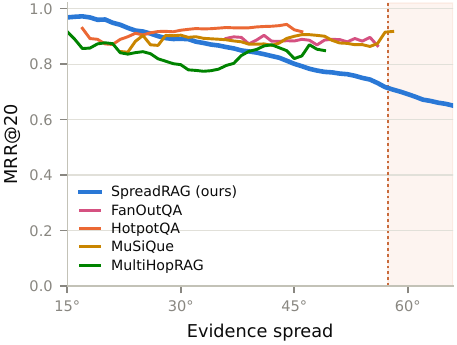}
\includegraphics[width=.24\textwidth]{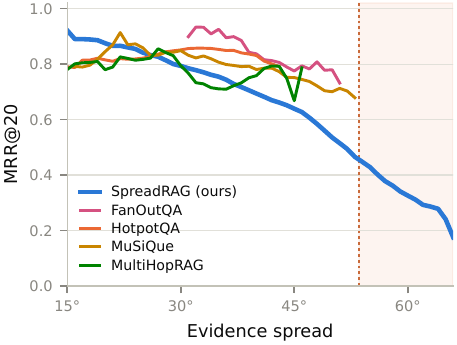}
\includegraphics[width=.24\textwidth]{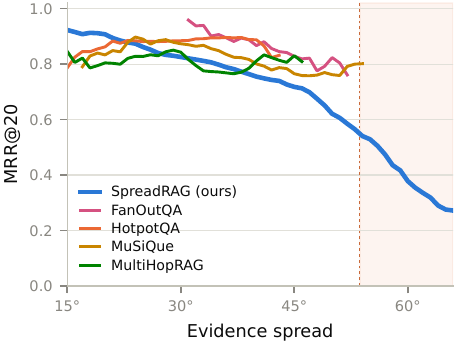}
\includegraphics[width=.24\textwidth]{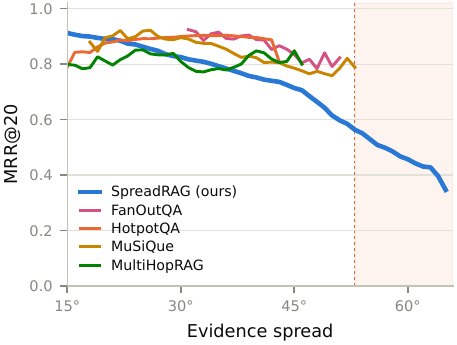}
\caption{\textbf{MRR@20 versus evidence spread for all native encoders.}}
\label{fig:appendix-mrr20}
\end{figure*}

Figures~\ref{fig:appendix-recall10}--\ref{fig:appendix-mrr20} show the
metric-level curves underlying Table~\ref{tab:appendix-native-summary}. Each
eight-panel figure fixes one retrieval metric and cutoff, while each panel
shows \texttt{SpreadRAG} together with the external multi-hop benchmarks for
one encoder. Recall measures recovery of all required evidence passages;
nDCG and MRR additionally weight their rank positions. Across cutoffs and
metrics, the recurring result is a decline in dense-retrieval quality as the
required evidence becomes more dispersed. The absolute levels differ by
dataset and encoder, but the within-dataset high-spread deterioration is the
relevant comparison.

\section{Benchmark Construction Details}
\label{app:construction-llm-systems}
This section documents the LLM systems used in the benchmark-construction
stages described in the main paper. Prompt variables are shown in square
brackets. In the production query-generation prompt, the symbol \(N\)
corresponds to the evidence count \(m\) used throughout the paper. The
construction pipeline used Qwen3.5-27B for query generation and Qwen3.6-27B
for the two-sided evidence-label validation. Evidence-set selection, query
generation, corpus canonicalization, and evidence-label validation remained
separate stages.

\subsection{Multi-Hop Query Generation}
\label{app:query-generation-prompt}
The generator received the title and summary of each selected evidence
passage, together with a relation-type hint and, when sampled, a surface-style
direction. Its system instruction began as follows:
\begin{quote}
\small
\textbf{System.} ``You are writing realistic RAG benchmark queries. You are
given \(N\) evidence facets, each summarized from a Wikipedia paragraph.
Write ONE natural user query whose answer requires ALL listed facets, then
briefly explain how each facet is needed.''
\end{quote}
The remainder of the system prompt required one coherent information need,
such as a comparison, explanation, timeline, decision-support request,
fact-check, thematic brief, or compact synthesis. Each facet had to function
as an answer constraint or subclaim rather than as an independent checklist
item. For loosely related facets, the model was instructed to construct a
plausible unifying scenario without concatenating unrelated trivia. It was
also instructed to use entity names naturally, vary the surface form, avoid
verbatim copying, and not mention benchmark-internal terms such as
\emph{evidence}, \emph{facet}, \emph{paragraph}, or \emph{source title}.

The user message had the following normalized form:
\begin{quote}
\small
\textbf{User.} Evidence facets ([\(m\)] total). Relation-type hint:
[RELATION]. Optional style direction: [STYLE]. For each numbered facet:
source title [TITLE] and facet summary [SUMMARY]. Write the query now and
return the JSON object.
\end{quote}
The required output was a JSON object containing a single \texttt{query} and
an \texttt{evidence\_usage\_rationale} array with exactly one sentence per
facet in input order. The rationale was retained for automatic validation,
whereas the released benchmark exposes the query rather than this
construction trace. The validator rejected malformed outputs, flat
enumerations, concatenated independent questions, missing per-facet
rationales, and rationales that described a facet as forced, tangential, or
otherwise weakly connected. These checks implement the main-paper requirement
that the fixed passage set be expressed as one coherent information need,
rather than as mechanically concatenated facts or independent subquestions.

\subsection{Evidence-Label False-Negative Judge}
\label{app:fn-judge-prompt}

An evidence-label false negative is a valid answer passage that is present in
the canonical corpus but omitted from the provisional gold set. As described
in the main paper's two-sided validation stage, the false-negative judge
searched for valid but unlabeled alternatives, with particular attention to
sibling passages from the same article. Candidate query--passage pairs were
first screened with a deliberately conservative binary judge:
\begin{quote}
\small
\textbf{System.} ``Answer with exactly YES or NO.''\\
\textbf{User.} [QUESTION] [PASSAGE] ``To answer the question above, is the
information in this passage genuinely needed? Be conservative: answer YES
only if the passage provides accurate information that answering the
question requires. Answer with exactly YES or NO.''
\end{quote}
This screen targeted plausible same-article alternatives rather than
arbitrary corpus passages. A positive screen was then checked by a
specific-fact judge whose system instruction was:
\begin{quote}
\small
\textbf{System.} ``You decide whether a passage is a genuine UNLABELED
POSITIVE for a multi-hop query: whether it actually supplies the specific
fact one of the query's sub-questions asks for. Reply with one JSON object
only.''
\end{quote}
The judge identified the matching subquestion, named the requested fact and
its qualifier (e.g., date, ordinal, edition, person, place, or event), and
quoted supporting text when present. It returned
\texttt{UNLABELED\_POSITIVE} only when the passage supplied that fact with
the matching qualifier; entity or topical overlap alone was explicitly
insufficient. The alternative verdict was
\texttt{NOT\_A\_POSITIVE}. This operationalizes the main-paper criterion that
an alternative must support the specific fact requested from the
corresponding gold passage, including its relevant entities, relations, and
qualifiers; topical similarity alone is insufficient. Screened candidates
were cleared only when the specific-fact judgment found no such support. Any
query with a confirmed valid but unlabeled alternative was discarded rather
than repaired.

\subsection{Evidence-Label False-Positive Judge}
\label{app:fp-judge-prompt}

An evidence-label false positive is a labeled passage that does not support
the generated query. As described in the main paper, the false-positive judge
examined every labeled passage for relevance, support for the requested fact,
and agreement with the named entity instance, year, edition, and scope. Every
labeled pair was first evaluated with the same binary system instruction and
the following support prompt:
\begin{quote}
\small
\textbf{System.} ``Answer with exactly YES or NO.''\\
\textbf{User.} [QUESTION] [PASSAGE] ``To answer the question above, does this
passage provide any information that is at all useful or relevant? Answer
YES if it contributes even slightly. Answer NO only if it is entirely
irrelevant and provides nothing helpful. Answer with exactly YES or NO.''
\end{quote}
A query was removed if any labeled passage received
\(P(\mathrm{useful}\mid q,p)<0.05\). The subsequent wrong-instance check
distinguished unsupported labels from thin but valid evidence. Its system
instruction was:
\begin{quote}
\small
\textbf{System.} ``You verify whether a labeled gold-evidence passage points
at the SAME specific instance that a sub-question of a multi-hop query
names. You answer only with a single JSON object.''
\end{quote}
The judge extracted the subquestion's named year or date, ordinal, edition or
volume, person, place, and scope, then compared those qualifiers with values
explicitly stated in the passage. It returned \texttt{DROP} only for an
explicit conflict and \texttt{KEEP} when the passage was generic, thin,
silent on a qualifier, or merely incomplete. The support screen and this
wrong-instance check jointly implement the main-paper rejection criterion:
a query is rejected when any labeled passage is irrelevant, fails to support
the requested fact, or refers to an incorrect entity instance, year, edition,
or scope. Qualifier-silent evidence was not treated as contradictory. As in
false-negative validation, affected query rows were discarded rather than
repaired.

\section{Qualitative Benchmark Examples}
\label{app:qualitative-examples}

Tables~\ref{tab:spreadrag-qual-ai-application}--%
\ref{tab:spreadrag-qual-probabilistic-logic} show four examples from the
released benchmark with \(m\in\{2,3\}\). We select examples concerning
artificial intelligence and computing to make the multi-evidence information
needs readily interpretable to an ML audience; they are qualitative
illustrations rather than a separate evaluation subset. Queries are shown in
full, while each gold passage is represented by the relevant excerpt.
Ellipses mark omitted intervening text. Public query and passage identifiers
refer to the released data.

\begin{table*}[t]
  \centering
  \small
  \setlength{\tabcolsep}{5pt}
  \renewcommand{\arraystretch}{1.12}
  \begin{tabular}{@{}p{0.19\textwidth}p{0.79\textwidth}@{}}
    \toprule
    \textbf{Item} & \textbf{Released text (relevant excerpt)} \\
    \midrule
    Query &
    How do the foundational components of AI knowledge representation, such
    as ontologies and knowledge bases, support the development of specialized
    applications like the opioid sleep monitoring system created by
    Fullpower and OPOS? \\
    \midrule
    Evidence 1 \newline
    \textit{Artificial intelligence} \newline
    Passage 1891 &
    A knowledge base is a body of knowledge represented in a form that can be
    used by a program. An ontology is the set of objects, relations, concepts,
    and properties used by a particular domain of knowledge. \\
    \addlinespace[2pt]
    Evidence 2 \newline
    \textit{Fullpower Technologies} \newline
    Passage 236172 &
    Fullpower develops an application in conjunction with opioid risk
    management company OPOS that combines artificial intelligence and sleep
    sensors to help monitor the effects of opioids on a patient's sleep
    cycles. \\
    \bottomrule
  \end{tabular}
  \caption{\textbf{Knowledge representation and an applied AI system
  (\(m=2\)).}
  Evidence~1 defines the representational components requested by the query,
  while Evidence~2 identifies the concrete monitoring application.
  Public query ID: \texttt{spreadrag\_003701}.}
  \label{tab:spreadrag-qual-ai-application}
\end{table*}

\begin{table*}[t]
  \centering
  \small
  \setlength{\tabcolsep}{5pt}
  \renewcommand{\arraystretch}{1.12}
  \begin{tabular}{@{}p{0.19\textwidth}p{0.79\textwidth}@{}}
    \toprule
    \textbf{Item} & \textbf{Released text (relevant excerpt)} \\
    \midrule
    Query &
    How do hybrid algorithms and local search methods both utilize cycle
    cutsets to manage complexity in constraint satisfaction problems? \\
    \midrule
    Evidence 1 \newline
    \textit{Hybrid algorithm (constraint satisfaction)} \newline
    Passage 64234 &
    An alternative to using this algorithm is to let search evaluate
    variables, but check at each step whether the remaining graph is a forest,
    and run inference if this is the case. In other words, instead of finding
    a set of variables at the beginning and use only them during search, the
    algorithm starts as a regular search; at each step, if the assigned
    variables form a cutset of the problem, inference is run to check
    satisfiability. \\
    \addlinespace[2pt]
    Evidence 2 \newline
    \textit{Local search (constraint satisfaction)} \newline
    Passage 49399 &
    Local search usually works on all variables, improving a complete
    assignment to them. However, local search can also be run on a subset of
    variables, using some other mechanism for the other variables. A proposed
    algorithm works on a cycle cutset, which is a set of variables that, if
    removed from the problem, makes it acyclic. \\
    \bottomrule
  \end{tabular}
  \caption{\textbf{Two uses of cutsets in constraint satisfaction
  (\(m=2\)).}
  The passages separately describe the hybrid-search trigger and the
  subset-based local-search construction.
  Public query ID: \texttt{spreadrag\_020220}.}
  \label{tab:spreadrag-qual-cutsets}
\end{table*}

\begin{table*}[t]
  \centering
  \small
  \setlength{\tabcolsep}{5pt}
  \renewcommand{\arraystretch}{1.12}
  \begin{tabular}{@{}p{0.19\textwidth}p{0.79\textwidth}@{}}
    \toprule
    \textbf{Item} & \textbf{Released text (relevant excerpt)} \\
    \midrule
    Query &
    What central thesis best frames the evolution of early computing from
    game development and time-sharing experiments to the emergence of
    language-processing tools for education? \\
    \midrule
    Evidence 1 \newline
    \textit{Alan Kotok} \newline
    Passage 314507 &
    At MIT, he became a member of the Tech Model Railroad Club, and after
    enrolling in MIT's first freshman programming class, he helped develop
    some of the earliest computer software including a digital audio program
    and what is sometimes called the first video game (Spacewar!). Together
    with his teacher John McCarthy and other classmates, he was part of the
    team that wrote the Kotok-McCarthy program which took part in the first
    chess match between computers. \\
    \addlinespace[2pt]
    Evidence 2 \newline
    \textit{Computer network} \newline
    Passage 41069 &
    In 1959, Christopher Strachey filed a patent application for time-sharing
    and John McCarthy initiated the first project to implement time-sharing
    of user programs at MIT. Stratchey passed the concept on to J.\ C.\
    R.\ Licklider at the inaugural UNESCO Information Processing Conference
    in Paris that year. McCarthy was instrumental in the creation of three of
    the earliest time-sharing systems (the Compatible Time-Sharing System in
    1961, the BBN Time-Sharing System in 1962, and the Dartmouth Time Sharing
    System in 1963). \\
    \addlinespace[2pt]
    \raggedright Evidence 3 \newline
    \textit{John Amsden Starkweather} \newline
    Passage 367275 &
    At that time most of the academic attention to computer software focused
    on quantitative analysis. \ldots{} Starkweather foresaw that psychology,
    education, and medicine would also need ways for computers to deal with
    language content. He first developed a programming language called
    COMPUTEST to allow students and teachers to access teaching materials and
    examinations by computer, even though the computer hardware needed to
    accomplish this at the time filled half of a classroom. \\
    \bottomrule
  \end{tabular}
  \caption{\textbf{Three developments in early computing (\(m=3\)).}
  The evidence passages supply the early game and computer-chess work, the
  time-sharing experiments, and the educational language-processing tool
  requested by the query.
  Public query ID: \texttt{spreadrag\_020006}.}
  \label{tab:spreadrag-qual-early-computing}
\end{table*}

\begin{table*}[t]
  \centering
  \small
  \setlength{\tabcolsep}{5pt}
  \renewcommand{\arraystretch}{1.12}
  \begin{tabular}{@{}p{0.19\textwidth}p{0.79\textwidth}@{}}
    \toprule
    \textbf{Item} & \textbf{Released text (relevant excerpt)} \\
    \midrule
    Query &
    Summarize the evolution of probabilistic logic from fuzzy formalisms and
    Bayesian hypothesis assignment to Jeffrey's radical probabilism,
    highlighting how each approach redefines the status of certainty and
    probability in logical systems. \\
    \midrule
    Evidence 1 \newline
    \textit{Probabilistic logic} \newline
    Passage 267065 &
    The approximate reasoning formalism proposed by fuzzy logic can be used to
    obtain a logic in which the models are the probability distributions and
    the theories are the lower envelopes. \\
    \addlinespace[2pt]
    Evidence 2 \newline
    \textit{Bayesian probability} \newline
    Passage 13927 &
    The Bayesian interpretation of probability can be seen as an extension of
    propositional logic that enables reasoning with hypotheses; that is, with
    propositions whose truth or falsity is unknown. In the Bayesian view, a
    probability is assigned to a hypothesis, whereas under frequentist
    inference, a hypothesis is typically tested without being assigned a
    probability. \\
    \addlinespace[2pt]
    Evidence 3 \newline
    \textit{Richard Jeffrey} \newline
    Passage 95135 &
    That works when the new data is certain. C.\ I.\ Lewis had argued that
    ``If anything is to be probable then something must be certain.'' There
    must, on Lewis' account, be some certain facts on which probabilities were
    conditioned. \ldots{} Jeffrey famously rejected Lewis' dictum and
    quipped, ``It's probabilities all the way down.'' He called this position
    radical probabilism. \\
    \bottomrule
  \end{tabular}
  \caption{\textbf{Three views of probability and certainty (\(m=3\)).}
  Each passage supplies one stage of the requested comparison: fuzzy
  probabilistic logic, Bayesian hypothesis assignment, and radical
  probabilism.
  Public query ID: \texttt{spreadrag\_018076}.}
  \label{tab:spreadrag-qual-probabilistic-logic}
\end{table*}

\section{Answer Generation and Claim-Coverage Details}
\label{app:rag-answer-system}

\subsection{Answer-Generation Setup}

The answer-generation experiment used Qwen3.6-27B and Gemma-4-31B-it under
the same condition-specific instructions. \textsc{Retrieved} supplied the
top-\(10\) passages from Nemotron-3, Qwen3-Embedding, or EmbeddingGemma;
\textsc{Gold Context} supplied all annotated gold passages in randomized
order; and \textsc{Closed Book} supplied no passages.

For retrieved contexts, the system and user instructions were:
\begin{quote}
\small
\textbf{System.} ``You answer questions strictly and only from the provided
passages.''\\
\textbf{User.} [PASSAGES] [QUESTION] Answer using only information stated in
the passages. Do not use outside or background knowledge. If required
information is absent, say that the passages do not contain it; do not guess
or fill it from memory. Give one organized answer.
\end{quote}
For \textsc{Gold Context}, the system instruction was ``You answer questions
using the provided passages as your only source of facts.'' The corresponding
user instruction explicitly permitted comparison, synthesis, and conclusions
provided that every factual statement came from the supplied passages; a
genuinely absent fact was to be noted without preventing the model from
answering the remaining parts. \textsc{Closed Book} used the system
instruction ``You answer questions from your own knowledge.'' Generation was
deterministic for all conditions.

\subsection{Required-Claim Extraction and Coverage Evaluation}
\label{app:soft-claim-coverage-prompt}

We extracted one required claim per gold passage, independently of the answer
model and context condition. The extraction judge used:
\begin{quote}
\small
\textbf{System.} ``You extract, from each evidence passage, the key fact that
a complete answer to a question must state. Reply with ONE JSON object
only.''\\
\textbf{User.} [QUESTION] [NUMBERED GOLD PASSAGES] For each passage, write
the single most important fact from that passage needed for a complete
answer. Make each fact a standalone sentence with an explicit entity, and
return the facts in passage order.
\end{quote}

We then used a fixed Qwen3.6-27B judge for the soft semantic-matching version
of required-claim coverage. We use the following prompt for soft
required-claim coverage:
\begin{quote}
\small
\textbf{System.} ``You check whether a candidate answer actually states
specific required facts. Reply with ONE JSON object only.''\\
\textbf{User.} [QUESTION] [CANDIDATE ANSWER] [NUMBERED REQUIRED FACTS] For
each required fact, decide whether the candidate answer \emph{states} that
fact. An unambiguous paraphrase counts. Mark it not stated when the answer
only says that the information is unavailable or absent from the passages,
mentions the topic vaguely, or gives a conflicting value. For each fact,
return a brief reason, the shortest supporting answer span (or
\texttt{NONE}), and a Boolean verdict.
\end{quote}
Required-claim coverage is the query-level fraction of these passage-aligned
facts marked as stated. This soft criterion credits semantically equivalent
wording while excluding topic-only mentions, abstentions, and contradictions.

\section{Evidence Spread and Query Alignment}

Evidence spread $\rho(E_q)$ is the smallest angular radius with which
any single direction can cover the gold passages for query $q$. To
measure the radius required by the encoded query itself, let $r_q$
denote the angle from its embedding to the farthest gold-passage
embedding. The alignment gap $\Delta_q = r_q - \rho(E_q)$ is
nonnegative by construction and is zero when the query points toward
a minimum-radius cap center. This distinction lets us ask whether
high-spread queries remain harder to retrieve even when their
alignment gaps are comparable.

Using Qwen3-Embedding-4B, we measured both quantities on four
benchmarks. The median alignment gap was $21.08^\circ$ on
\texttt{SpreadRAG}, $27.57^\circ$ on MuSiQue, $30.60^\circ$ on
MultiHopRAG, and $23.90^\circ$ on FanOutQA. The Spearman correlation
between $\rho(E_q)$ and $r_q$ was strongest on \texttt{SpreadRAG}
($0.896$), followed by FanOutQA ($0.768$), MultiHopRAG ($0.604$),
and MuSiQue ($0.502$).

On \texttt{SpreadRAG}, the mean query radius increased from
$53.20^\circ$ in the lowest spread quintile to $76.65^\circ$ in the
highest, while Recall@20 fell from 93.88\% to 23.67\%. To examine
whether this decline persisted at comparable alignment gaps, we
restricted the comparison to queries with $\Delta_q$ between
$9.2^\circ$ and $17.5^\circ$. Within this band, Recall@20 was
99.6\% in the lowest spread quintile and 28.6\% in the highest.
Thus, even when the encoded query incurred a similar excess radius
over the geometric minimum, retrieval recovered a smaller fraction
of the gold passages at high spread.

\end{document}